\documentclass[prd, reprint, onecolumn, nofootinbib, amsmath, amssymb, aps, floatfix]{revtex4-2}

\usepackage{graphicx}
\usepackage{dcolumn}
\usepackage{bm}
\usepackage{hyperref}
\usepackage[utf8]{inputenc}
\usepackage{booktabs}
\usepackage{xcolor}
\usepackage{natbib}
\usepackage{xcolor}
\usepackage{amsmath}

\begin{document}

\title{Effect of non-zero plasma density on the thresholds of Cherenkov radiation in the QED vacuum}

\author{Tales A. O. Gomes}
\email{tales.gomes@edu.ufes.br}
\affiliation{Núcleo de Astrofísica e Cosmologia (Cosmo-Ufes) \& Departamento de Física, Universidade Federal do Espírito Santo, Av. Fernando Ferrari 514, Vitória, 29075-910, ES, Brazil}

\author{S. V. Bulanov}
\email{sergei.bulanov@eli-laser.eu}
\affiliation{Extreme Light Infrastructure ERIC, ELI Beamlines Facility project, Za Radnicí 835, Dolní Břežany, 25241, Czech Republic}

\author{A. J. Macleod}
\email{alexander.macleod@eli-laser.eu}
\affiliation{Extreme Light Infrastructure ERIC, ELI Beamlines Facility project, Za Radnicí 835, Dolní Břežany, 25241, Czech Republic}

\author{M. Jirka}
\email{martin.jirka@eli-laser.eu}
\affiliation{Faculty of Nuclear Sciences and Physical Engineering, Czech Technical University in Prague, Břehová 7, 115 19 Prague, Czech Republic}
\affiliation{Extreme Light Infrastructure ERIC, ELI Beamlines Facility project, Za Radnicí 835, Dolní Břežany, 25241, Czech Republic}

\author{Jaziel G. Coelho}
\email{jaziel.coelho@ufes.br}
\affiliation{Núcleo de Astrofísica e Cosmologia (Cosmo-Ufes) \& Departamento de Física, Universidade Federal do Espírito Santo, Av. Fernando Ferrari 514, Vitória, 29075-910, ES, Brazil}
\affiliation{Divisão de Astrofísica, Instituto Nacional de Pesquisas Espaciais, Avenida dos Astronautas 1758, São José dos Campos, 12227-010, SP, Brazil}

\author{Jorge A. Rueda}
\email{jorge.rueda@icranet.org}
\affiliation{ICRANet, Piazza della Repubblica 10, Pescara, I-65122, Italy}
\affiliation{Dipartimento di Fisica e Scienze della Terra, Università degli Studi di Ferrara, Via Saragat 1, Ferrara, I-44122, Italy}

\begin{abstract}
In strong electromagnetic fields, the quantum electrodynamics (QED) vacuum is birefringent, with refractive indices above unity, so that ultrarelativistic charged particles can emit Cherenkov radiation. A plasma, in contrast, usually lowers the refractive index. We study the competition between these effects for the relativistically streaming electron-positron plasma of pulsar magnetospheres, combining the Euler-Heisenberg vacuum with the dielectric response of a cold pair beam. In a pure pair plasma, Cherenkov emission is weak and confined below the relativistic gyrofrequency. In the QED vacuum, both modes radiate up to the pair-production cutoff if the particle exceeds the Cherenkov emission threshold. In the combined medium, the plasma sets thresholds and opens a gap between plasma- and QED-dominated bands, which closes above a critical field $B_{\rm crit}$. The radiated power per particle is set by the pair-production cutoff and is nearly independent of field strength and plasma. The same analysis applies to laser-electron collisions in a plasma.
\end{abstract}

\maketitle

\section{Introduction}
\label{sec:intro}

Pulsar magnetospheres are among the most extreme environments in the universe, with magnetic fields that approach and, in magnetars, exceed the Schwinger critical field, $B_S=m_e^2c^3/(e\hbar)\approx4.41\times10^{13}$~G, where nonlinear quantum electrodynamical (QED) effects could be relevant. Here, we aim to study quantum vacuum Cherenkov radiation (QVCR)~\cite{erber1966high, dremin2002cherenkov} in these environments \cite{macleod2019cherenkov}. 

A charged particle emits Cherenkov radiation when it moves faster than the phase velocity of light in the medium~\cite{Cherenkov1934, Vavilov1934, TammFrank1937, Ginzburg1979}. In the classical vacuum, the refractive index is exactly unity and the process is kinematically forbidden. In quantum electrodynamics (QED), a strong external field polarizes the vacuum through virtual electron-positron pairs~\cite{heisenberg1936, schwinger1951, Akhiezer1965, Berestetskii1982, Ruffini2010}. The polarized vacuum is birefringent and, up to a cutoff frequency set by pair creation, has a refractive index $n\geq1$ for both polarization modes~\cite{Toll1952, BialynickaBirula1970, Adler1971, TsaiErber1975, HeylHernquist1997, Heinzl2006, Marklund2006, DiPiazza2012, Battesti2013, Fedotov2023}. QVCR has been studied in strong laser pulses and magnetic fields~\cite{SchwingerTsaiErber1976, Ginzburg-Tsytovich1979, ritus1985, gonoskov2022}, in a photon gas~\cite{Marklund2005NJP} and in Lorentz-violating vacua~\cite{Altschul2007PRD, Altschul2007PRL}. In a strong field, it is not an independent process but a limit of a single synergic emission together with synchrotron or Compton radiation~\cite{SchwingerTsaiErber1976, bulanov2019synergic, Jirka2023}.

Regarding the astrophysical systems of interest here, Macleod \textit{et al.}~\cite{macleod2019cherenkov} showed that in pulsar magnetic fields QVCR can become the dominant radiation mechanism in some regimes. In our recent work, Gomes \textit{et al.}~\cite{Gomes2026}, we showed that QVCR also has direct consequences for pulsar physics, providing an additional channel for electron-positron pair creation, which may sustain the radio emission of pulsars lying within or below the classical death valley~\cite{ChenRuderman1993}. The pairs created in the cascade, however, fill the magnetosphere with a plasma of density $n_\pm=\mathcal{M}n_{\rm GJ}$, where the multiplicity can reach $\mathcal{M}\sim10^5$~\cite{timokhin2019}, and a plasma usually lowers the refractive index~\cite{Ginzburg1970}. Therefore, we here investigate the naturally arising question whether QVCR persists in the pair plasma of pulsar magnetospheres, and how the plasma modifies it. The same competition between vacuum polarization and plasma dispersion arises in the laboratory, when an ultrarelativistic electron collides with an intense laser pulse in a tenuous plasma and QVCR becomes part of the synergic Cherenkov-Compton process~\cite{bulanov2019synergic, Jirka2023}.

In pulsar magnetospheres the field strength spans several orders of magnitude, with $\mathcal{B}\equiv B/B_S\sim10^{-6}$--$10^{-4}$ for millisecond pulsars, $10^{-3}$--$10^{-1}$ for canonical pulsars and $1$--$10^2$ for magnetars~\cite{HardingLai2006, KaspiBeloborodov2017}, where $B$ is inferred from the rotation period $P$ and its first derivative, $\dot P$~\cite{OstrikerGunn1969, LorimerKramer2005}. Vacuum birefringence in such fields has been probed through the optical~\cite{Mignani2017} and X-ray~\cite{Taverna2022} polarization of neutron stars~\cite{LaiHo2003}. The magnetospheres are filled with a relativistic electron-positron plasma~\cite{Sturrock1971, RudermanSutherland1975}, whose density is set by the Goldreich-Julian density~\cite{goldreich1969, MichelLi1999}, $n_{\rm GJ} \approx B/e c P \approx 3.1 \times 10^{12} \, \mathcal{B} \left(1\,{\rm s}/{P}\right) {\rm cm}^{-3}$. This plasma competes with the vacuum in a non-trivial way: an isotropic plasma lowers the index below unity, whereas a strongly magnetized pair plasma supports subluminal Alfv\'en-like waves below the cyclotron resonance~\cite{AronsBarnard1986, Lyutikov1999}. Combined plasma and vacuum dispersion has been studied for wave propagation, nonlinear modes, photon splitting, and mode conversion~\cite{Marklund2006, Marklund2005PPCF, Brodin2006, Brodin2007PRL, LaiHo2002}, but its consequences for Cherenkov emission, particularly the thresholds and emitted power, remain undetermined.

In this work, we determine the frequency thresholds, emission bands, radiated power, and polarization of Cherenkov radiation in a relativistically streaming, magnetized pair plasma embedded in the polarized QED vacuum, and in the crossed-field configuration of laser-electron collisions. We find that the plasma sets the low-frequency thresholds and, below a critical field that separates millisecond pulsars from canonical pulsars and magnetars, opens a gap between plasma- and QED-dominated emission bands, whereas the radiated power is set by the vacuum and is practically unaffected by the plasma; the emission is partially linearly polarized, with a degree fixed by the QED vacuum. Section~\ref{sec:wave_equation} gives the dispersion relations for a streaming magnetized pair plasma, the QED vacuum, and their combination, while Sec.~\ref{sec:cherenkov} applies them to Cherenkov kinematics and power. Section~\ref{sec:discussion} discusses the results in the context of pulsar magnetospheres and laser experiments, and Sec.~\ref{sec:conclusion} summarizes our conclusions. The derivations are given in Appendices~\ref{app:derivation} and \ref{app:polarization_overlap}.

\section{Electromagnetic Wave Equation}
\label{sec:wave_equation}

A wave of frequency $\omega$ and wave vector $\vec{k}$ has phase velocity $v_{\rm ph}=\omega/|\vec{k}|$ and refractive index $n=|\vec{k}|c/\omega$. For ultrarelativistic particles, it is convenient to use the wave Lorentz factor
\begin{equation}\label{eq:gamma_ph}
    \gamma_{\rm ph}(\omega) = \frac{1}{\sqrt{1 - v_{\rm ph}^2/c^2}} = \frac{n(\omega)}{\sqrt{n(\omega)^2 - 1}},
\end{equation}
which is real only for subluminal waves ($n > 1$) and tends to infinity in the classical vacuum. In a medium with dielectric tensor $\bar{\bar{\epsilon}}$ and inverse permeability tensor $\bar{\bar{\mu}}^{-1}$, Faraday's and Amp\`ere-Maxwell's laws give
\begin{equation}\label{eq:master_wave}
    \vec{n} \times \left[ \bar{\bar{\mu}}^{-1} \cdot (\vec{n} \times \delta\vec{E}) \right] + \bar{\bar{\epsilon}} \cdot \delta\vec{E} = 0,
\end{equation}
with $\vec{n} = c\vec{k}/\omega$. We take $\vec{B}_0 = B_0\hat{z}$ and $\vec{k} = k(\sin\theta\,\hat{x} + \cos\theta\,\hat{z})$; the derivations are given in Appendix~\ref{app:derivation}.

\subsection{Magnetized pair plasma}
\label{subsec:plasma_prop}

\begin{figure*}[t]
\centering
\includegraphics[width=0.49\textwidth]{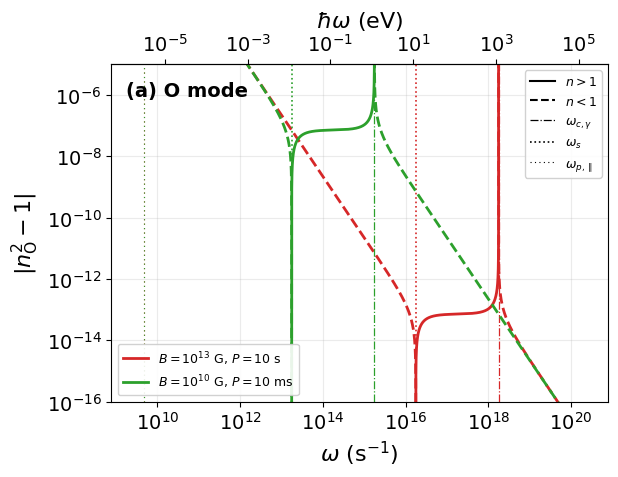}\hfill
\includegraphics[width=0.49\textwidth]{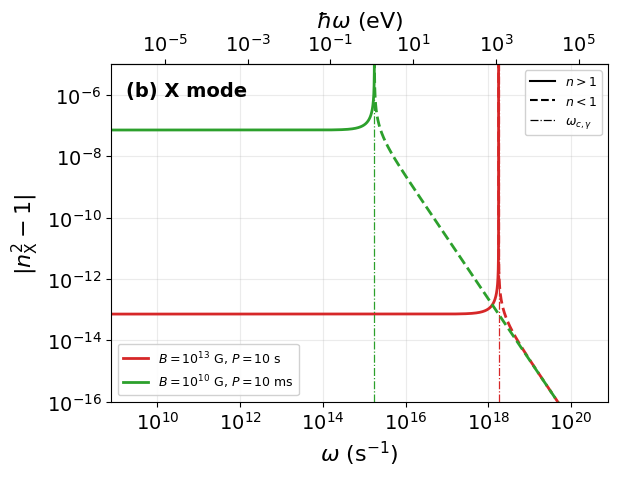}
\caption{\label{fig:n_plasma}$|n^2-1|$ of the (a) O and (b) X modes, Eq.~\eqref{eq:disp_X_rel}, for perpendicular propagation in a pair plasma streaming with $\gamma_0=10^2$ at $n_\pm=\mathcal{M}n_{\rm GJ}$, $\mathcal{M}=10^5$, as a function of $\omega$ (bottom axis) and $\hbar\omega$ (top axis), for $B=10^{13}$~G, $P=10$~s (red, $\sigma\simeq1.4\times10^{13}$) and $B=10^{10}$~G, $P=10$~ms (green, $\sigma\simeq1.4\times10^{7}$). Solid lines: $n>1$; dashed lines: $n<1$; gaps: $n^2<0$. Dot-dashed lines mark $\omega_{c,\gamma}\approx1.8\times10^{18}$ and $1.8\times10^{15}$~s$^{-1}$ ($\hbar\omega_{c,\gamma}\approx1.2$~keV and $1.2$~eV); the stop band up to $\omega_{UH}$ is too narrow to be resolved. (a) The O mode is cut off at $\omega_{p,\parallel}\approx4.7\times10^{9}$~s$^{-1}$ (thin dotted line, the same in both cases) and is subluminal between $\omega_s=\omega_{c,\gamma}/\gamma_0$ (dotted lines) and $\omega_{c,\gamma}$. (b) Below the resonance the X mode approaches $n_{\rm X}^2-1=1/\sigma$.}
\end{figure*}

We consider a cold electron-positron plasma streaming along $\vec{B}_0$ with velocity $v_0=\beta_0c$, as for the secondary pairs on the open field lines of pulsars, where $\gamma_0\sim10$--$10^3$~\cite{RudermanSutherland1975, Lyutikov1999, timokhin2019}. With the laboratory-frame density $n_\pm$, $\omega_p^2=4\pi n_\pm e^2/m_e$ and $\omega_c = e B_0 / (m_e c)$, the relativistic inertia for transverse and longitudinal oscillations defines
\begin{equation}\label{eq:omega_rel_def}
    \omega_{p,\perp}^2 = \frac{\omega_p^2}{\gamma_0}, \qquad \omega_{p,\parallel}^2 = \frac{\omega_p^2}{\gamma_0^3}, \qquad \omega_{c,\gamma} = \frac{\omega_c}{\gamma_0}.
\end{equation}
Without a magnetic field, transverse waves have $n^2 = 1 - \omega_{p,\perp}^2/\omega^2 < 1$. In a magnetized pair plasma, the eigenmodes are the linearly polarized X ($\delta\vec{E}$ perpendicular to the $\vec{k}$-$\vec{B}_0$ plane) and O ($\delta\vec{E}$ in that plane) waves~\cite{AronsBarnard1986, Lyutikov1998}, with (Appendices~\ref{app:plasma_rest} and \ref{app:streaming})
\begin{align}
    n_{\rm X}^2 &= 1 - \frac{\omega_{p,\perp}^2}{\omega^2}\,\frac{\Omega^2}{\Omega^2 - \omega_{c,\gamma}^2}, \label{eq:disp_X_RL}\\
    n_{\rm O}^2\sin^2\theta &\simeq \left(1-\frac{\omega_{p,\parallel}^2}{\Omega^2}\right)\left(n_{\rm X}^2-n_{\rm O}^2\cos^2\theta\right), \label{eq:disp_O_strong}
\end{align}
where $\Omega\equiv\omega-kv_0\cos\theta$ is the Doppler-shifted frequency and Eq.~\eqref{eq:disp_O_strong} holds for $\gamma_0\gg1$ away from the resonance. For perpendicular propagation ($\theta=\pi/2$, $\Omega=\omega$)
\begin{equation}\label{eq:disp_X_rel}
    n_{\rm X}^2 = 1 - \frac{\omega_{p,\perp}^2}{\omega^2 - \omega_{c,\gamma}^2}, \qquad n_{\rm O}^2 = \left(1 - \frac{\omega_{p,\parallel}^2}{\omega^2}\right)n_{\rm X}^2.
\end{equation}
The X mode is subluminal below the resonance, $0<\omega<\omega_{c,\gamma}$, does not propagate in the stop band $\omega_{c,\gamma}<\omega<\omega_{UH}=(\omega_{c,\gamma}^2+\omega_{p,\perp}^2)^{1/2}$, and is superluminal above it. The O mode is subluminal only in the band
\begin{equation}\label{eq:O_band_plasma}
    \omega_s<\omega<\omega_{c,\gamma}, \qquad \omega_s\equiv\frac{\omega_{UH}}{(1+\gamma_0^2)^{1/2}}\simeq\frac{\omega_{c,\gamma}}{\gamma_0},
\end{equation}
which is absent for a plasma at rest and exists for $\gamma_0^2\sigma>1$, where
\begin{equation}\label{eq:sigma}
    \sigma\equiv\frac{\omega_{c,\gamma}^2}{\omega_{p,\perp}^2}=\frac{B_0^2}{4\pi n_\pm\gamma_0m_ec^2}\simeq6.2\times10^{19}\,\frac{\mathcal{B}}{\mathcal{M}\gamma_0}\left(\frac{P}{1\,{\rm s}}\right),
\end{equation}
where the last form holds for $n_\pm=\mathcal{M}n_{\rm GJ}$. The condition $\gamma_0^2\sigma>1$ then reads $B_0>7\times10^{-4}\,(\mathcal{M}/10^5)(10^2/\gamma_0)(1\,{\rm s}/P)$~G and is satisfied throughout pulsar magnetospheres, which are strongly magnetized, $\sigma\gg1$, even for $\mathcal{M}\gamma_0\sim10^8$. In the subluminal bands, Eq.~\eqref{eq:gamma_ph} gives
\begin{align}
    \gamma_{\rm ph,p}^{\rm X} &= \left[1+\sigma\left(1-\frac{\omega^2}{\omega_{c,\gamma}^2}\right)\right]^{1/2}, \label{eq:gamma_X_pure_plasma}\\
    \gamma_{\rm ph,p}^{\rm O} &\simeq \left[1+\sigma\left(\frac{\omega_{c,\gamma}^2}{\omega_{c,\gamma}^2-\omega^2}-\frac{\omega_{c,\gamma}^2}{\gamma_0^2\omega^2}\right)^{-1}\right]^{1/2}, \label{eq:gamma_O_pure_plasma}
\end{align}
In a pure pair plasma, Cherenkov emission is therefore possible only below the cyclotron resonance (Fig.~\ref{fig:n_plasma}).

\subsection{QED vacuum}
\label{subsec:qed_prop}

For photon energies below the pair-production threshold and slowly varying fields, vacuum polarization is described by the Euler-Heisenberg Lagrangian~\cite{heisenberg1936, Toll1952}
\begin{equation}\label{eq:EH_lagrangian}
    \mathcal{L} = \frac{\mathbf{E}^2 - \mathbf{B}^2}{8\pi} + \frac{\kappa}{2}\left[ \left(\mathbf{E}^2 - \mathbf{B}^2\right)^2 + 7\left(\mathbf{E}\cdot\mathbf{B}\right)^2 \right],
\end{equation}
where $4\pi\kappa = \alpha/(45\pi B_S^2)$ and $\alpha = e^2/(\hbar c)$. Linearized around $\vec{B}_0$, it gives diagonal QED tensors $\bar{\bar{\epsilon}}_{\rm QED}$ and $\bar{\bar{\mu}}_{\rm QED}^{-1}$ (Appendix~\ref{app:EH}). For arbitrary frequencies, the dispersion relation takes the invariant form~\cite{RITUS1972, ritus1985}
\begin{equation}\label{eq:qed_disp}
    \omega^2 - |\vec{k}|^2 c^2 = \frac{\mu^2_{\rm O,X}(\chi_\gamma)\,c^4}{\hbar^2},
\end{equation}
where $\mu_{\rm O,X}$ is the invariant photon mass and $\chi_\gamma = \hbar|\vec{k}\times\vec{B}_0|/(m_e c B_S) \approx (\hbar \omega/m_e c^2)\mathcal{B}\sin\theta$ the photon quantum parameter. For $\chi_\gamma \ll 1$
\begin{equation}\label{eq:mu_low}
    \mu_{\rm O,X}^2 = -\alpha m_e^2\left[\frac{11\pm 3}{90\pi}\chi_\gamma^2 + i\sqrt{\frac{3}{2}}\frac{3\pm 1}{16}\chi_\gamma e^{-8/(3\chi_\gamma)}\right],
\end{equation}
with the upper sign for the O mode. The real part reproduces the Euler-Heisenberg birefringence~\cite{Toll1952, Adler1971, ritus1985}, and the imaginary part gives the absorption by single-photon pair creation~\cite{Toll1952, erber1966high}, which is exponentially small for $\chi_\gamma\ll1$. Retaining the real part, one obtains
\begin{equation}\label{eq:disp_real_mag}
    \omega^2 - |\vec{k}|^2 c^2 + \kappa_{\rm O,X}\,c^2 \big(\vec{k}\times\vec{\mathcal{B}}\big)^2 = 0,
\end{equation}
with $\kappa_{\rm O} = 7\alpha/(45\pi)\approx3.61\times10^{-4}$ and $\kappa_{\rm X} = 4\alpha/(45\pi)\approx2.06\times10^{-4}$. In the notation of Refs.~\cite{macleod2019cherenkov, bulanov2019synergic}, $\kappa_\pm=(11\mp3)\alpha/(90\pi)$, i.e., $\kappa_+=\kappa_{\rm X}$ and $\kappa_-=\kappa_{\rm O}$. For perpendicular propagation and to first order in $\kappa_{\rm O,X}\mathcal{B}^2$, we have
\begin{equation}\label{eq:npar}
    n_{\rm O} = 1 + \frac{\kappa_{\rm O}}{2}\,\mathcal{B}^2, \qquad n_{\rm X} = 1 + \frac{\kappa_{\rm X}}{2}\,\mathcal{B}^2,
\end{equation}
where the O (X) mode has $\delta\vec{E}$ parallel (perpendicular) to $\vec{B}_0$~\cite{Berestetskii1982, Marklund2006, Pegoraro2019}. The description holds up to the pair-production threshold $\chi_\gamma \sim 1$, which sets the cutoff
\begin{equation}\label{eq:omega_max}
    \omega_{\max} \approx \frac{m_e c^2}{\hbar \mathcal{B}} \approx 7.8 \times 10^{20} \, \mathcal{B}^{-1} \,{\rm s}^{-1}
\end{equation}
for perpendicular propagation. Below it, the wave Lorentz factor is frequency independent
\begin{equation}\label{eq:gamma_qed}
    \gamma_{\rm ph,QED}^{\rm O,X} \approx \frac{1}{\sqrt{\kappa_{\rm O,X}\mathcal{B}^2}}\approx\begin{cases}53\,\mathcal{B}^{-1} & \text{(O)},\\ 70\,\mathcal{B}^{-1} & \text{(X)}.\end{cases}
\end{equation}

\subsection{QED vacuum and pair plasma}
\label{subsec:qed_plasma_prop}

In the combined medium, the electric susceptibilities of the plasma and of the vacuum add, while the inverse permeability is that of the QED vacuum. Because the eigenvectors of both media are the same linear O and X modes, the dispersion relation factorizes for any $\theta$ (Appendices~\ref{app:combined} and \ref{app:streaming}); for a plasma at rest it agrees with that of Brodin \textit{et al.}~\cite{Brodin2006}. To leading order in $\kappa_{\rm O,X}\mathcal{B}^2$ and in the plasma susceptibility, Eqs.~\eqref{eq:disp_X_RL}--\eqref{eq:disp_O_strong} become
\begin{align}
    n_{\rm X}^2 &\simeq 1+\kappa_{\rm X}\mathcal{B}^2\sin^2\theta - \frac{\omega_{p,\perp}^2}{\omega^2}\,\frac{\Omega^2}{\Omega^2-\omega_{c,\gamma}^2}, \label{eq:nX_rel_qed}\\
    n_{\rm O}^2\sin^2\theta &\simeq \left(1-\frac{\omega_{p,\parallel}^2}{\Omega^2}\right) \nonumber\\
    &\quad\times\left(n_{\rm X,p}^2+\kappa_{\rm O}\mathcal{B}^2\sin^2\theta-n_{\rm O}^2\cos^2\theta\right), \label{eq:nO_rel_qed}
\end{align}
where $n_{\rm X,p}^2$ is the pure-plasma index~\eqref{eq:disp_X_RL}. The QED terms depend on $\mathcal{B}\sin\theta$, and the cutoff becomes $\omega_{\max}/\sin\theta$.

For perpendicular propagation,
\begin{align}
    n_{\rm X}^2 &\simeq 1 + \kappa_{\rm X}\mathcal{B}^2 - \frac{\omega_{p,\perp}^2}{\omega^2 - \omega_{c,\gamma}^2}, \label{eq:nX_perp_qed}\\
    n_{\rm O}^2 &\simeq \left(1 - \frac{\omega_{p,\parallel}^2}{\omega^2}\right)\left(1 + \kappa_{\rm O}\mathcal{B}^2 - \frac{\omega_{p,\perp}^2}{\omega^2 - \omega_{c,\gamma}^2}\right). \label{eq:nO_perp_qed}
\end{align}
The vacuum raises the index by $\kappa_{\rm O,X}\mathcal{B}^2$ at all frequencies, whereas the plasma raises it below the resonance and lowers it above. Above $\omega_{c,\gamma}$ both modes cross a stop band and a band with $n<1$, and become subluminal again at
\begin{equation}\label{eq:omega_th_X}
    \omega_{\rm th}^{\rm O,X} \simeq \sqrt{\omega_{c,\gamma}^2 + \left(\omega_*^{\rm O,X}\right)^2}, \qquad \omega_*^{\rm O,X} \equiv \frac{\omega_{p,\perp}}{\sqrt{\kappa_{\rm O,X}\mathcal{B}^2}},
\end{equation}
up to $\omega_{\max}$. Below the resonance, where the plasma term is $\simeq1/\sigma$, the X mode is subluminal, whereas the O mode is subluminal only above
\begin{equation}\label{eq:omega_th_O}
    \omega_{\rm l}^{\rm O} \simeq \frac{\omega_{p,\parallel}}{\sqrt{\kappa_{\rm O}\mathcal{B}^2+1/\sigma}},
\end{equation}
which reduces to $\omega_s$ for $\kappa_{\rm O}\mathcal{B}^2\ll1/\sigma$.

\begin{figure*}[t]
\centering
\includegraphics[width=0.49\textwidth]{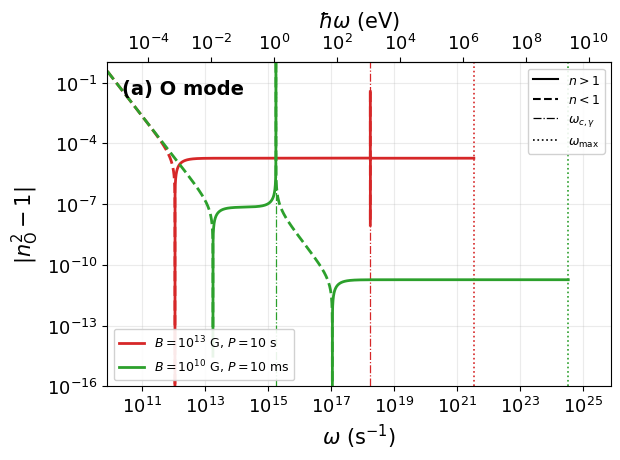}\hfill
\includegraphics[width=0.49\textwidth]{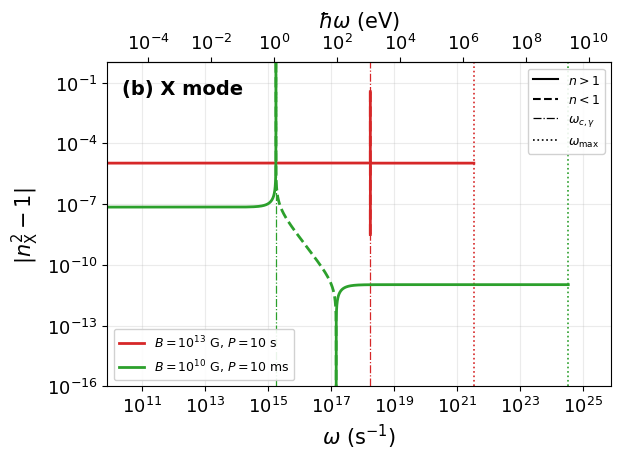}
\caption{\label{fig:n_coupled}$|n^2-1|$ of the (a) O and (b) X modes in the QED+plasma medium for perpendicular propagation, Eqs.~\eqref{eq:nX_perp_qed}--\eqref{eq:nO_perp_qed}, for the parameters of Fig.~\ref{fig:n_plasma}, up to the cutoff $\omega_{\max}$ (dotted lines); line styles as in Fig.~\ref{fig:n_plasma}. For $B=10^{13}$~G, $P=10$~s (red, $B\gg B_{\rm crit}$), the QED plateau $n^2-1\simeq\kappa_{\rm O,X}\mathcal{B}^2\approx1.9\times10^{-5}$ (O) and $1.1\times10^{-5}$ (X) extends up to $\omega_{\max}\approx3.4\times10^{21}$~s$^{-1}$ ($\hbar\omega_{\max}\approx2.3$~MeV), interrupted only by the narrow resonant structure at $\omega_{c,\gamma}$; the O mode is subluminal above $\omega_{\rm l}^{\rm O}\approx1.1\times10^{12}$~s$^{-1}$. For $B=10^{10}$~G, $P=10$~ms (green, $B\ll B_{\rm crit}$), a plasma band below $\omega_{c,\gamma}$, with $n^2-1\simeq1/\sigma\approx7\times10^{-8}$, is separated by a gap from the QED band, which starts at $\omega_{\rm th}\approx1.1\times10^{17}$ (O) and $1.4\times10^{17}$~s$^{-1}$ (X) ($\hbar\omega_{\rm th}\approx72$ and $95$~eV), with $n^2-1\simeq1.9\times10^{-11}$ (O) and $1.1\times10^{-11}$ (X), and extends up to $\omega_{\max}\approx3.4\times10^{24}$~s$^{-1}$ ($\hbar\omega_{\max}\approx2.3$~GeV).}
\end{figure*}

The band structure depends on which term dominates $n^2-1\simeq\kappa_{\rm O,X}\mathcal{B}^2+1/\sigma$ below the resonance. QED dominates for $\kappa_{\rm O,X}\mathcal{B}^2\sigma>1$, i.e., $\omega_{c,\gamma}>\omega_*^{\rm O,X}$, which for $n_\pm=\mathcal{M}n_{\rm GJ}$ holds above the critical field
\begin{equation}\label{eq:B_crit}
    B_{\rm crit}^{\rm O,X}=\left(\frac{4\pi m_ec\,B_S^2}{e\,\kappa_{\rm O,X}}\,\frac{\mathcal{M}\gamma_0}{P}\right)^{1/3}\approx\begin{cases}1.6\times10^{8}  \text{(O)}\\ 1.9\times10^{8}  \text{(X)}\end{cases}(\mathcal{M}\gamma_0)^{1/3}\left(\frac{P}{1\,{\rm s}}\right)^{-1/3}{\rm G}.
\end{equation}
For $\mathcal{M}=10^5$ and $\gamma_0=10^2$, $B_{\rm crit}^{\rm X}\approx4.1\times10^{10}\,(P/1\,{\rm s})^{-1/3}$~G. For $B\gg B_{\rm crit}$, the thresholds collapse onto the resonance and QED dominates the whole range below $\omega_{\max}$. For $B\ll B_{\rm crit}$ each mode splits into a plasma-dominated band below $\omega_{c,\gamma}$ and a QED-dominated band $\omega_{\rm th}^{\rm O,X}<\omega<\omega_{\max}$, separated by a gap with $n<1$ (Fig.~\ref{fig:n_coupled}). 

Quasi-parallel propagation reduces to the perpendicular case with $\mathcal{B}\to\mathcal{B}\theta$ and $\omega_{c,\gamma}\to\omega_{\rm res}$. In the limit $\theta\to0$ the QED terms vanish and the plasma alone gives $n_{\rm X}^2-1\simeq(4\gamma_0^4\sigma)^{-1}$ below it.

\section{Cherenkov Emission Dynamics}
\label{sec:cherenkov}

Following Ginzburg~\cite{Ginzburg1979, Ginzburg1996}, an electron (or positron) with energy $\mathcal{E}_0 = \gamma_e m_e c^2$ and momentum $\mathbf{p}_0$ that emits a photon of frequency $\omega$ and wave vector $\mathbf{k}$, with $|\mathbf{k}|=\omega n(\omega)/c$, conserves
\begin{equation}\label{eq:energy}
    \mathcal{E}_0 = \mathcal{E}_1 + \hbar \omega, \qquad \mathbf{p}_0 = \mathbf{p}_1 + \hbar \mathbf{k}.
\end{equation}
Eliminating $\mathcal{E}_1$ and $\mathbf{p}_1$ with $\mathcal{E}_1^2 - p_1^2 c^2 = m_e^2 c^4$ gives the photon frequency including recoil,
\begin{equation}\label{eq:Ch-freq}
    \hbar \omega = \frac{2\left(p_0 c\, n(\omega)\cos\vartheta - \mathcal{E}_0\right)}{n^2(\omega) - 1},
\end{equation}
where $\vartheta$ is the angle between $\mathbf{k}$ and the particle velocity $\beta_e c$. For $n > 1$ the right-hand side is positive only if $\cos\vartheta > 1/(\beta_e n)$, which requires
\begin{equation}\label{eq:Ch-thre}
    \beta_e > \frac{1}{n(\omega)} \;\Longleftrightarrow\; \gamma_e > \gamma_{\rm ph}(\omega).
\end{equation}
For a frequency-independent index this is the vacuum threshold $\gamma_e>[2(n-1)]^{-1/2}$~\cite{dremin2002cherenkov, macleod2019cherenkov, bulanov2019synergic}. In a dispersive medium, it restricts the emission to the bands where $\gamma_{\rm ph}(\omega)<\gamma_e$. We take $\psi=\pi/2$, for which the perpendicular indices apply.

\begin{figure*}[t]
    \centering
\includegraphics[width=0.49\textwidth]{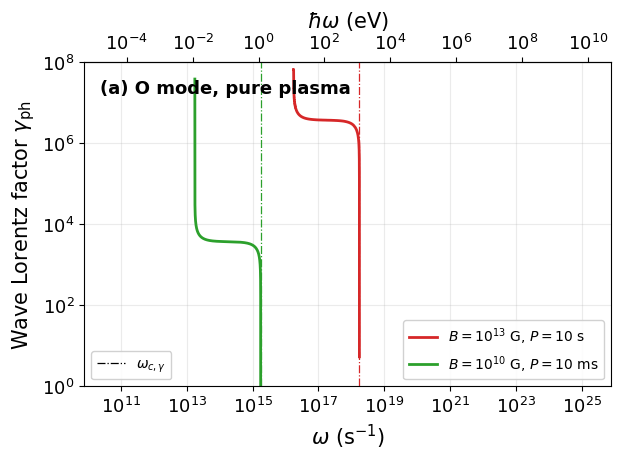}\hfill
    \includegraphics[width=0.49\textwidth]{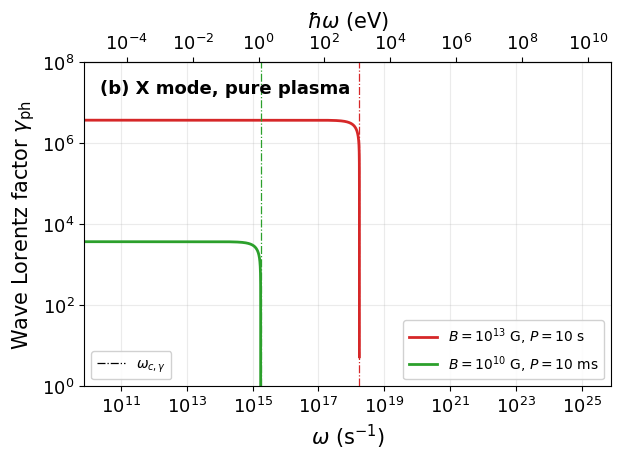}\\[2pt]
    \includegraphics[width=0.49\textwidth]{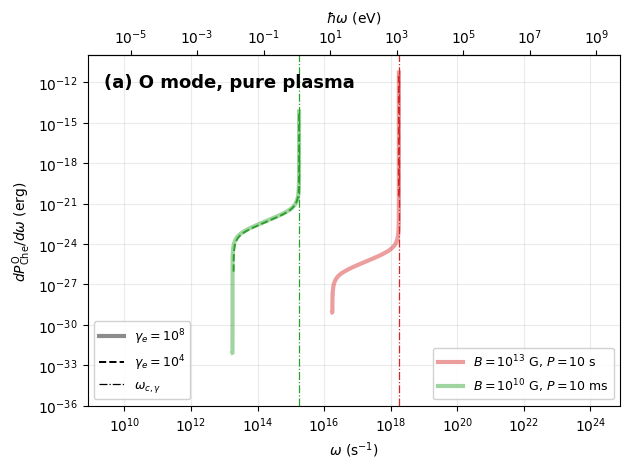}\hfill
    \includegraphics[width=0.49\textwidth]{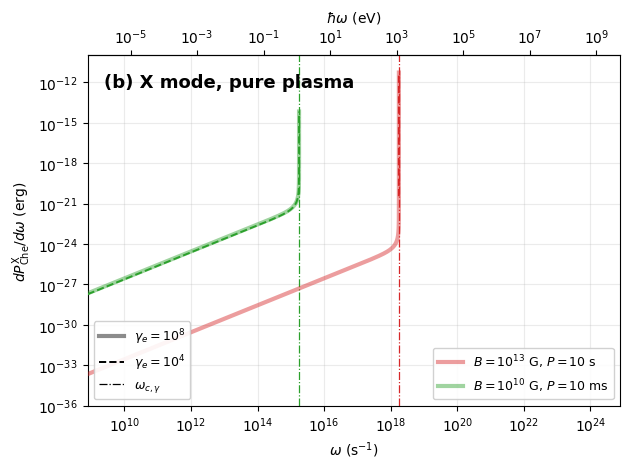}
    \caption{\label{fig:cherenkov_plasma}Cherenkov emission in the pure streaming pair plasma for perpendicular propagation and the parameters of Fig.~\ref{fig:n_plasma}: O mode (left) and X mode (right). Top: wave Lorentz factor $\gamma_{\rm ph}(\omega)$, Eqs.~\eqref{eq:gamma_X_pure_plasma}--\eqref{eq:gamma_O_pure_plasma}; emission occurs where $\gamma_{\rm ph}<\gamma_e$. Bottom: spectral power, Eq.~\eqref{eq:power_spectrum}, for $\gamma_e=10^8$ (thick light lines) and $\gamma_e=10^4$ (thin dashed lines). Dot-dashed lines mark $\omega_{c,\gamma}$. The X band extends from $\omega=0$ to $\omega_{c,\gamma}$ and the O band from $\omega_s$ to $\omega_{c,\gamma}$, with plateau $\gamma_{\rm ph}\simeq\sqrt{1+\sigma}\approx3.7\times10^6$ (red) and $3.7\times10^3$ (green). For $\gamma_e<\sqrt{1+\sigma}$ (red, $\gamma_e=10^4$), the emission is confined to a narrow resonant band just below $\omega_{c,\gamma}$, which appears as a vertical spike.}
\end{figure*}

Neglecting recoil in the small-angle regime ($\vartheta=\theta_{\rm Che} \ll 1$) and projecting the classical Cherenkov field onto the two linear eigenmodes~\cite{macleod2019cherenkov} (Appendix~\ref{app:polarization_overlap}) gives
\begin{equation}\label{eq:power_spectrum}
    \frac{d P_{\rm Che}^{\rm O,X}}{d\omega} = \frac{\alpha \hbar}{2}\, \omega \sin^2\theta_{\rm Che}^{\rm O,X}, \qquad \sin^2\theta_{\rm Che}^{\rm O,X} = 1-\frac{1}{\beta_e^2 n_{\rm O,X}^2} \simeq \frac{1}{\big(\gamma_{\rm ph}^{\rm O,X}\big)^2}-\frac{1}{\gamma_e^2},
\end{equation}
and the total power
\begin{equation}\label{eq:power_integral}
    P_{\rm Che}^{\rm O,X} = \frac{\alpha \hbar}{2}\int_{\gamma_{\rm ph}<\gamma_e} \omega\left[\frac{1}{\big(\gamma_{\rm ph}^{\rm O,X}(\omega)\big)^2}-\frac{1}{\gamma_e^2}\right] d\omega .
\end{equation}
We evaluate Eq.~\eqref{eq:power_integral} for particles above the threshold of each medium, for the two cases of Fig.~\ref{fig:n_plasma} ($\omega_{p,\perp}^2\approx2.2\times10^{23}$~s$^{-2}$ in both). The resulting spectra are shown in Figs.~\ref{fig:cherenkov_plasma} and \ref{fig:cherenkov_qed}, and the active bands are summarized in Table~\ref{tab:cherenkov_regimes}.

\subsection{Constant magnetic field configuration}

In the pure magnetized pair plasma, the largest wave Lorentz factor is the Alfv\'en-like plateau of Eq.~\eqref{eq:gamma_X_pure_plasma}, $\gamma_{\rm ph,p}\le\sqrt{1+\sigma}\approx3.7\times10^{6}$ ($B=10^{13}$~G) and $3.7\times10^{3}$ ($B=10^{10}$~G). For $\gamma_e>\sqrt{1+\sigma}$ the whole band $0<\omega<\omega_{c,\gamma}$ radiates, and Eq.~\eqref{eq:power_integral} gives
\begin{equation}\label{eq:power_plasma}
    P_{\rm Che}^{\rm X (plasma)} = \frac{\alpha \hbar}{4}\, \omega_{p,\perp}^2 \left[\ln(1+\sigma) - \frac{\sigma}{\gamma_e^2}\right] \simeq \frac{\alpha \hbar}{4}\, \omega_{p,\perp}^2 \ln(1+\sigma) \approx \begin{cases} 1.3 \times 10^{-5}\,{\rm erg\,s}^{-1} & (B=10^{13}\,{\rm G}),\\ 7.0 \times 10^{-6}\,{\rm erg\,s}^{-1} & (B=10^{10}\,{\rm G}).\end{cases}
\end{equation}
The O mode, which radiates in $\omega_s<\omega<\omega_{c,\gamma}$, gives approximately the same power.

In magnetized QED vacuum, both modes radiate over $0 < \omega < \omega_{\max}$ for $\gamma_e>\gamma_{\rm ph,QED}^{\rm O,X}$, i.e., $\gamma_e>232$ (O) and $307$ (X) for $B=10^{13}$~G, and $\gamma_e>2.3\times10^{5}$ (O) and $3.1\times10^{5}$ (X) for $B=10^{10}$~G. The power is
\begin{equation}\label{eq:power_qed}
\begin{split}
    P_{\rm Che}^{\rm O,X (QED)} &= \frac{\alpha \hbar}{4}\left(\kappa_{\rm O,X} \mathcal{B}^2 - \frac{1}{\gamma_e^2}\right) \omega_{\max}^2 \simeq \frac{\alpha\hbar}{4}\,\kappa_{\rm O,X}\left(\frac{m_ec^2}{\hbar}\right)^2 \\
    &\approx \begin{cases} 4.2 \times 10^8 \, {\rm erg\,s}^{-1} & \text{(O)},\\ 2.4 \times 10^8 \, {\rm erg\,s}^{-1} & \text{(X)},\end{cases}
\end{split}
\end{equation}
for $\gamma_e^2\kappa_{\rm O,X}\mathcal{B}^2\gg1$. Since $\omega_{\max}\propto\mathcal{B}^{-1}$, the power is the same in both cases, and $P^{\rm O}/P^{\rm X}=7/4$ corresponds to a linear polarization degree of $3/11\approx27\%$ along the O mode.

\begin{figure*}[t]
    \centering
    \includegraphics[width=0.49\textwidth]{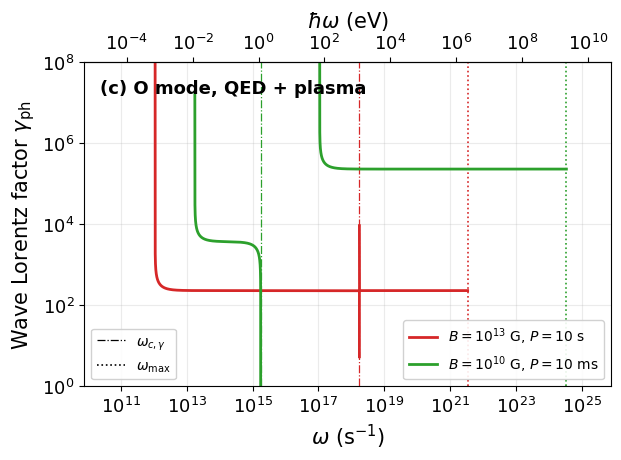}\hfill
    \includegraphics[width=0.49\textwidth]{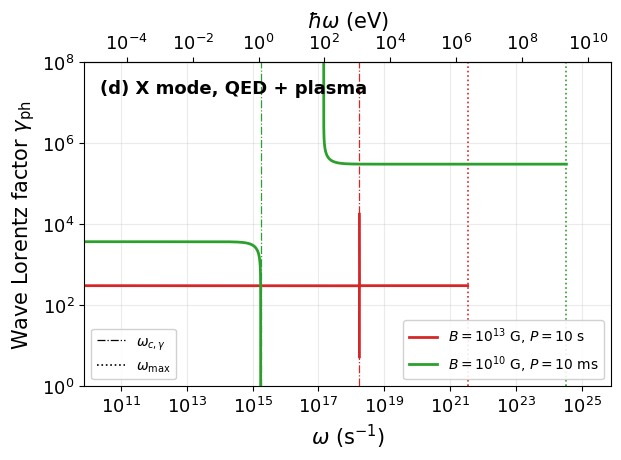}\\[2pt]
    \includegraphics[width=0.49\textwidth]{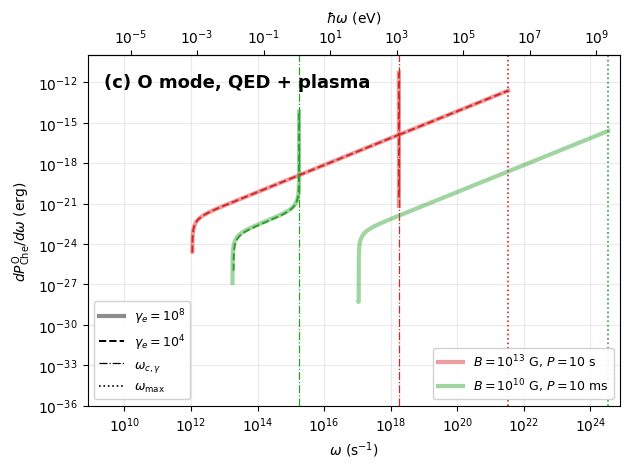}\hfill
    \includegraphics[width=0.49\textwidth]{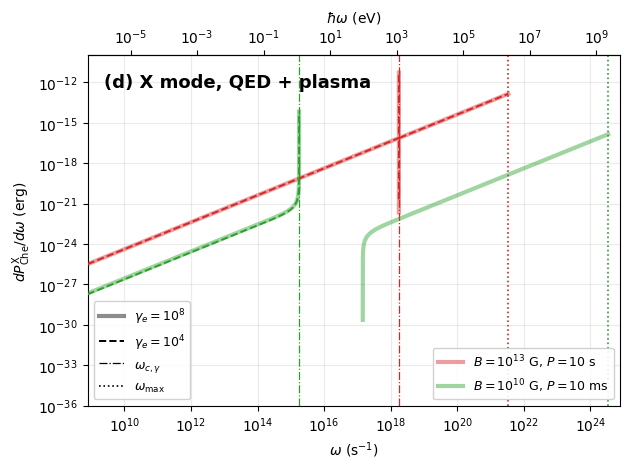}
    \caption{\label{fig:cherenkov_qed}Same as Fig.~\ref{fig:cherenkov_plasma} in the QED+plasma medium, Eqs.~\eqref{eq:nX_perp_qed}--\eqref{eq:nO_perp_qed}, up to the cutoff $\omega_{\max}$ (dotted lines). The QED plateau is $(\kappa_{\rm O,X}\mathcal{B}^2)^{-1/2}\approx2.3\times10^2$ (O) and $3.1\times10^2$ (X) for the red case ($B\gg B_{\rm crit}$), where the QED band extends down to the resonance. For the green case ($B\ll B_{\rm crit}$) the plateau is $2.3\times10^5$ (O) and $3.1\times10^5$ (X). The QED band starts at $\omega_{\rm th}^{\rm O,X}$ ($\hbar\omega_{\rm th}\approx72$ and $95$~eV), above the plasma band, and it is closed for $\gamma_e=10^4$.}
\end{figure*}

Finally, in the magnetized QED+plasma medium the threshold is again $\gamma_e>\gamma_{\rm ph,QED}^{\rm O,X}$, and the QED band starts at the frequency where $\gamma_{\rm ph}=\gamma_e$,
\begin{equation}\label{eq:omega_e}
    \omega_e^2=\omega_{c,\gamma}^2+\frac{\omega_{p,\perp}^2}{\kappa_{\rm O,X}\mathcal{B}^2-\gamma_e^{-2}}\approx\big(\omega_{\rm th}^{\rm O,X}\big)^2 .
\end{equation}
For $B=10^{10}$~G ($B\ll B_{\rm crit}$), this gives $\omega_{\rm th}\approx1.1\times10^{17}$ (O) and $1.4\times10^{17}$~s$^{-1}$ (X) ($\hbar\omega_{\rm th}\approx72$ and $95$~eV), separated by a gap from the plasma band below $\omega_{c,\gamma}$. For $B=10^{13}$~G ($B\gg B_{\rm crit}$), $\omega_e\simeq\omega_{c,\gamma}$ and the emission extends down to the resonance. Integrating Eq.~\eqref{eq:power_integral} with Eq.~\eqref{eq:nX_perp_qed} from $\omega_e$ to $\omega_{\max}$ gives
\begin{equation}\label{eq:power_O_coupled}
    P_{\rm Che}^{\rm O,X} \simeq \frac{\alpha\hbar}{4}\,\omega_{p,\perp}^2\left(u-1-\ln u\right), \qquad u\equiv\left(\kappa_{\rm O,X}\mathcal{B}^2-\frac{1}{\gamma_e^{2}}\right)\frac{\omega_{\max}^2-\omega_{c,\gamma}^2}{\omega_{p,\perp}^2},
\end{equation}
where, for the O mode, Eq.~\eqref{eq:nO_perp_qed} adds a correction of relative order $\gamma_0^{-2}$. The leading term $(\alpha\hbar/4)\,\omega_{p,\perp}^2u$ is the pure-QED power~\eqref{eq:power_qed}. Since $u\simeq\kappa_{\rm O,X}(m_ec^2/\hbar)^2/\omega_{p,\perp}^2\approx1.0\times10^{15}$ (O) and $5.6\times10^{14}$ (X) in both cases, the plasma correction $(1+\ln u)/u\sim10^{-13}$ is negligible. The power is therefore given by Eq.~\eqref{eq:power_qed} in both field regimes, which differ only in the low-frequency edge of the emission band (Fig.~\ref{fig:cherenkov_qed}).

\begin{table*}[t]
\caption{\label{tab:cherenkov_regimes}Active Cherenkov emission bands and asymptotic wave Lorentz factors of the O and X modes for perpendicular propagation in a magnetized pair plasma streaming with Lorentz factor $\gamma_0$, in the QED vacuum, and in the combined medium. $\sigma$, $\omega_s$, $\omega_{\rm th}^{\rm O,X}$, $\omega_*^{\rm O,X}$, $\omega_{\rm l}^{\rm O}$ and $B_{\rm crit}$ are given by Eqs.~\eqref{eq:sigma}, \eqref{eq:O_band_plasma}, \eqref{eq:omega_th_X}, \eqref{eq:omega_th_O} and \eqref{eq:B_crit}. For a plasma at rest ($\gamma_0=1$), the pure-plasma O band is absent.}
\renewcommand{\arraystretch}{1.35}
\begin{ruledtabular}
\begin{tabular}{lccc}
\textbf{Medium} & \textbf{Mode} & \textbf{Emission band(s)} & \textbf{Asymptotic} $\gamma_{\rm ph}$ \\
\hline
Pair plasma & X & $0 < \omega < \omega_{c,\gamma}$ & $\simeq\sqrt{1+\sigma}$ \,\,($\omega \ll \omega_{c,\gamma}$) \\
& O & $\omega_s < \omega < \omega_{c,\gamma}$ \,\,($\gamma_0>1$) & $\simeq\sqrt{1+\sigma}$ \,\,($\omega_s\ll\omega \ll \omega_{c,\gamma}$) \\
\hline
QED vacuum & O & $0 < \omega < \omega_{\max}$ & $(\kappa_{\rm O}\mathcal{B}^2)^{-1/2} \approx 53\,\mathcal{B}^{-1}$ \\
& X & $0 < \omega < \omega_{\max}$ & $(\kappa_{\rm X}\mathcal{B}^2)^{-1/2} \approx 70\,\mathcal{B}^{-1}$ \\
\hline
QED+plasma, $B \ll B_{\rm crit}$ & X & $0 < \omega < \omega_{c,\gamma}$ & $\simeq\sqrt{1+\sigma}$ \,\,($\omega \ll \omega_{c,\gamma}$) \\
& & and $\omega_{\rm th}^{\rm X}\simeq\omega_*^{\rm X} < \omega < \omega_{\max}$ & $\simeq(\kappa_{\rm X}\mathcal{B}^2)^{-1/2}$ \,\,($\omega \gg \omega_*^{\rm X}$) \\
\cline{2-4}
& O & $\omega_{\rm l}^{\rm O}\simeq\omega_s < \omega < \omega_{c,\gamma}$ & $\simeq\sqrt{1+\sigma}$ \,\,($\omega_s\ll\omega \ll \omega_{c,\gamma}$) \\
& & and $\omega_{\rm th}^{\rm O}\simeq\omega_*^{\rm O} < \omega < \omega_{\max}$ & $\simeq(\kappa_{\rm O}\mathcal{B}^2)^{-1/2}$ \,\,($\omega \gg \omega_*^{\rm O}$) \\
\hline
QED+plasma, $B \gg B_{\rm crit}$ & X & $0 < \omega < \omega_{\max}$ \,\,(except $\omega_{c,\gamma}<\omega<\omega_{\rm th}^{\rm X}$) & $\simeq(\kappa_{\rm X}\mathcal{B}^2)^{-1/2}$ \,\,($\omega \neq \omega_{c,\gamma}$) \\
& O & $\omega_{\rm l}^{\rm O} < \omega < \omega_{\max}$ \,\,(except $\omega_{c,\gamma}<\omega<\omega_{\rm th}^{\rm O}$) & $\simeq(\kappa_{\rm O}\mathcal{B}^2)^{-1/2}$ \,\,($\omega \gg \omega_{\rm l}^{\rm O}$) \\
\end{tabular}
\end{ruledtabular}
\end{table*}

\subsection{Crossed-field configuration}

\begin{figure*}[t]
    \centering
    \includegraphics[width=0.49\textwidth]{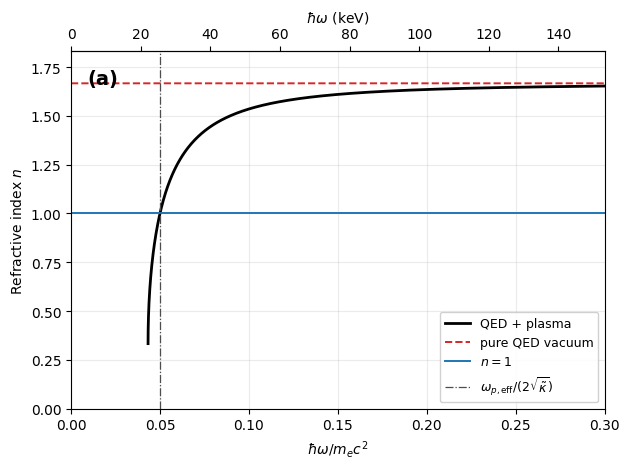}\hfill
    \includegraphics[width=0.49\textwidth]{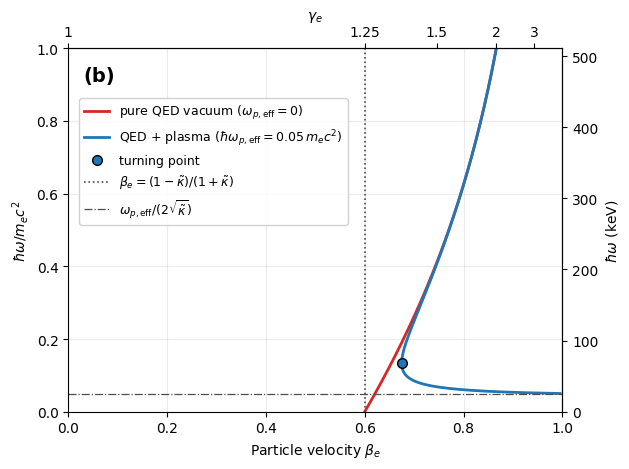}
    \caption{\label{fig:Fig2ab}Crossed-field configuration with illustrative parameters $\tilde{\kappa}=0.25$ and $\hbar\omega_{p,\rm eff}=0.05\,m_ec^2$ ($\tilde\kappa$ is exaggerated for visibility; physical values are $\tilde\kappa\sim10^{-10}$ for $\mathcal{E}=10^{-3}$). The top (a) and right (b) axes give the photon energy. (a) Refractive index, Eq.~\eqref{eq:refr-ind}, with plasma (black) and in the pure QED vacuum (red dashed, $n=(1+\tilde\kappa)/(1-\tilde\kappa)$); with plasma, $n$ is cut off at $(1-\tilde\kappa)^{1/2}\omega_{p,\rm eff}$ and exceeds unity (blue line) for $\omega>\omega_{p,\rm eff}/(2\sqrt{\tilde{\kappa}})$ (dot-dashed line). (b) Frequency of forward emission ($\vartheta=0$), Eq.~\eqref{eq:Ch-freq}, versus the particle velocity $\beta_e$ (top axis: $\gamma_e$), in the pure QED vacuum (red) and with plasma (blue). The pure-QED threshold is $\beta_e=(1-\tilde\kappa)/(1+\tilde\kappa)=0.6$ (dotted line). With plasma, the threshold rises to the turning point (dot, $\beta_e\approx0.675$, $\hbar\omega\approx0.13\,m_ec^2$), above which the forward emission has two branches; the lower one tends to $\omega_{p,\rm eff}/(2\sqrt{\tilde\kappa})$ (dot-dashed line).}
\end{figure*}

The framework extends to the crossed-field configuration ($\vec{E}_0\perp\vec{B}_0$, $|\vec{E}_0|=|\vec{B}_0|$) of an ultrarelativistic electron colliding head-on with an intense laser pulse in a tenuous plasma~\cite{bulanov2019synergic, Jirka2023}. Here the relativistic correction to the plasma response comes from the quiver motion of the plasma electrons in the laser field, $\langle\gamma\rangle\simeq(1+a_0^2)^{1/2}$ for circular polarization, which reduces the plasma frequency to $\omega_{p,\rm eff}=\omega_p\langle\gamma^{-1}\rangle^{1/2}\simeq\omega_p/(1+a_0^2)^{1/4}$, as in relativistic transparency~\cite{Mourou2006}; $\omega_{p,\rm eff}$ plays the role of $\omega_{p,\perp}$ in Eq.~\eqref{eq:omega_rel_def}. For the two polarization states of Refs.~\cite{macleod2019cherenkov, bulanov2019synergic}, with $\tilde{\kappa}_\pm=\kappa_\pm\mathcal{E}^2$, $\mathcal{E}=E_0/E_S$, $E_S=B_S$ and $\kappa_\pm=(11\mp3)\alpha/(90\pi)$, the dispersion relation for head-on propagation reads
\begin{equation}\label{eq:equde}
    \omega^2 - k^2 c^2 + (\omega + kc)^2\tilde{\kappa}_\pm - \omega_{p,\rm eff}^2 = 0,
\end{equation}
whose solution is
\begin{equation}\label{eq:refr-ind}
    n(\omega) = \frac{\tilde{\kappa}\omega + \sqrt{\omega^2 - (1-\tilde{\kappa})\omega_{p,\rm eff}^2}}{(1-\tilde{\kappa})\omega}.
\end{equation}
For $\omega_{p,\rm eff}=0$, $n_\pm-1\simeq2\tilde\kappa_\pm=(11\mp3)\alpha\mathcal{E}^2/(45\pi)$~\cite{bulanov2019synergic}, and the threshold~\eqref{eq:Ch-thre} reduces to $\beta_e>1-2\tilde\kappa$. With plasma, $n$ exceeds unity only for $\omega>\omega_{p,\rm eff}/(2\sqrt{\tilde\kappa})$, and Eq.~\eqref{eq:Ch-freq} shows that the plasma raises the velocity threshold and splits the forward emission into two frequencies for a given $\beta_e$ (Fig.~\ref{fig:Fig2ab}).

For $\tilde\kappa\ll1$ and $\omega\gg\omega_{p,\rm eff}$, $n\simeq1+2\tilde\kappa-\omega_{p,\rm eff}^2/(2\omega^2)$, so that
\begin{equation}\label{eq:gamma_cf}
    \gamma_{\rm ph}^{(\pm)}(\omega) \simeq \left( 4\tilde\kappa_{\pm} - \frac{\omega_{p,\rm eff}^2}{\omega^2} \right)^{-1/2},
\end{equation}
and emission occurs between $\omega_{\rm th}=\omega_{p,\rm eff}/(4\tilde\kappa_\pm)^{1/2}$ and $\omega_{\max}\approx m_ec^2/(2\hbar\mathcal{E})$, the latter set by $\chi_\gamma=2\hbar\omega\mathcal{E}/(m_ec^2)\sim1$. Integrating Eq.~\eqref{eq:power_integral} from the frequency at which $\gamma_{\rm ph}=\gamma_e$ gives the analogue of Eq.~\eqref{eq:power_O_coupled}
\begin{equation}\label{eq:cf_power}
    P_{\rm Che}^{(\pm)} \simeq \frac{\alpha\hbar}{4}\,\omega_{p,\rm eff}^2\left(u-1-\ln u\right), \qquad u\equiv\left(4\tilde\kappa_\pm-\frac{1}{\gamma_e^2}\right)\frac{\omega_{\max}^2}{\omega_{p,\rm eff}^2},
\end{equation}
whose leading term, $(\alpha\hbar/4)\,\kappa_\pm(m_ec^2/\hbar)^2$, coincides with the field-independent magnetic result~\eqref{eq:power_qed}.

\section{Discussion}
\label{sec:discussion}

The results of Sec.~\ref{sec:cherenkov} show a clear division of roles between the two components of the medium. The plasma determines where the emission starts: it confines the pure-plasma emission below $\omega_{c,\gamma}$, sets the low-frequency thresholds $\omega_{\rm th}^{\rm O,X}$ and $\omega_{\rm l}^{\rm O}$, and, below $B_{\rm crit}$, opens a gap between the plasma and QED bands. Relativistic streaming lowers these thresholds, since $\omega_{\rm l}^{\rm O}\propto\gamma_0^{-3/2}$ and $\omega_*^{\rm O,X}\propto\gamma_0^{-1/2}$, whereas the multiplicity raises them as $\mathcal{M}^{1/2}$. The QED vacuum, in contrast, determines how much power is emitted, which is set by the pair-production cutoff and is the same with or without plasma. The vacuum also sets the particle threshold. For a pitch angle $\psi$ the QED indices depend on $\mathcal{B}\sin\psi$, so that $\gamma_{\rm ph,QED}^{\rm O,X}\to\gamma_{\rm ph,QED}^{\rm O,X}/\sin\psi$ and $\omega_{\max}\to\omega_{\max}/\sin\psi$, the power~\eqref{eq:power_qed} is unchanged, and emission in the QED band requires
\begin{equation}\label{eq:chi_threshold}
    \chi_e\equiv\gamma_e\mathcal{B}\sin\psi>\kappa_{\rm O,X}^{-1/2}\approx
    \begin{cases}53 & \text{(O)},\\ 70 & \text{(X)},\end{cases}
\end{equation}
which also holds for crossed fields, where $\chi_e=2\gamma_e\mathcal{E}$ for head-on collisions and Eq.~\eqref{eq:gamma_cf} gives $\gamma_e>(4\tilde\kappa_\pm)^{-1/2}$. Thus, QVCR occurs only well within the quantum regime, independently of the field configuration.

\begin{figure*}[t]
    \centering
    \includegraphics[width=0.49\textwidth]{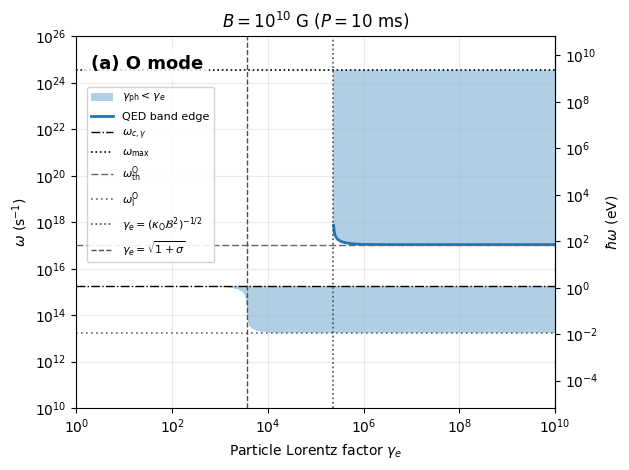}\hfill
    \includegraphics[width=0.49\textwidth]{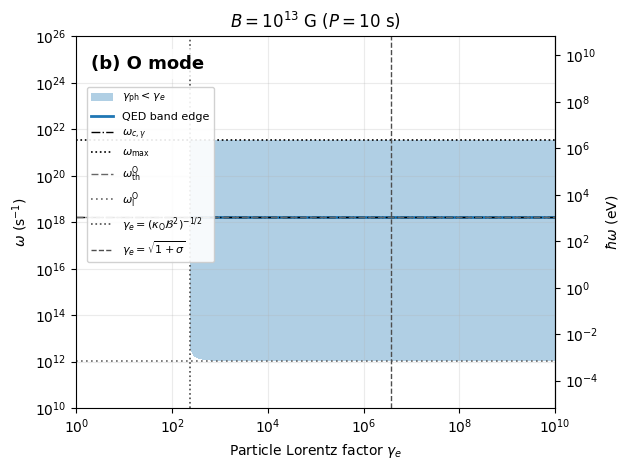}\\[2pt]
    \includegraphics[width=0.49\textwidth]{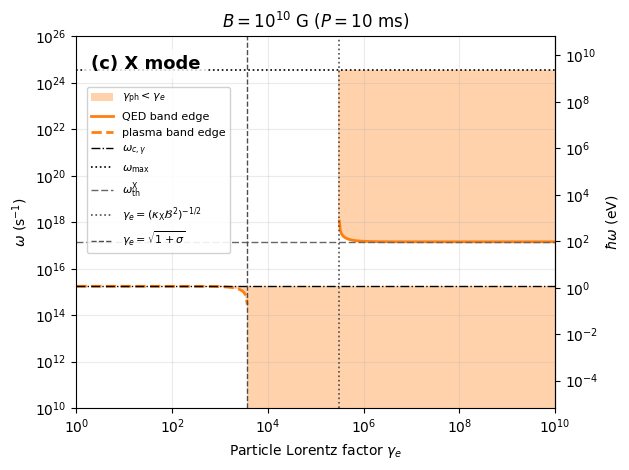}\hfill
    \includegraphics[width=0.49\textwidth]{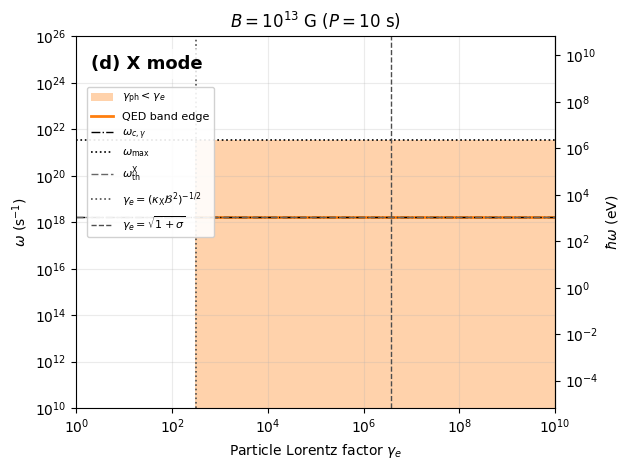}
    \caption{\label{fig:bands_gammae}Cherenkov emission bands as functions of the particle Lorentz factor $\gamma_e$ in the QED+plasma medium, for perpendicular propagation, $\gamma_0=10^2$ and $\mathcal{M}=10^5$: O mode (top) and X mode (bottom), for $B=10^{10}$~G, $P=10$~ms (left, $B\ll B_{\rm crit}$) and $B=10^{13}$~G, $P=10$~s (right, $B\gg B_{\rm crit}$); the right axis gives the photon energy. Shaded regions: frequencies where $\gamma_{\rm ph}(\omega)<\gamma_e$. Solid lines: lower edge of the QED band, Eq.~\eqref{eq:omega_e}, which tends to $\omega_{\rm th}^{\rm O,X}$ (gray dashed) for $\gamma_e\to\infty$; dashed line in panel (c): lower edge of the X plasma band, $\omega_1^2=\omega_{c,\gamma}^2+\omega_{p,\perp}^2(1-\gamma_e^2)$. Horizontal lines mark $\omega_{c,\gamma}$ (dot-dashed), $\omega_{\max}$ (dotted) and $\omega_{\rm l}^{\rm O}$; vertical lines mark $\gamma_e=(\kappa_{\rm O,X}\mathcal{B}^2)^{-1/2}$ (dotted) and $\gamma_e=\sqrt{1+\sigma}$ (dashed). The narrow resonant bands just below $\omega_{c,\gamma}$, which radiate for any $\gamma_e$, are not resolved.}
\end{figure*}

In pulsar magnetospheres, two populations of leptons are relevant (Fig.~\ref{fig:bands_gammae}). Primary particles accelerated in the gaps reach $\gamma_e\sim10^6$--$10^7$, limited by curvature radiation reaction~\cite{RudermanSutherland1975, timokhin2019}, and secondary pairs with $\gamma\sim10^2$--$10^3$~\cite{timokhin2019}. In the strong-field case ($B=10^{13}$~G), the QED threshold for $\psi=\pi/2$, $\gamma_e>232$ (O) and $307$ (X), lies far below the plasma plateau $\sqrt{1+\sigma}\approx3.7\times10^6$: energetic secondaries with large pitch angles already radiate in the QED band, and primaries need only $\sin\psi\gtrsim2\times10^{-5}$. For the millisecond pulsar ($B=10^{10}$~G), the order is reversed. The plasma band opens for $\gamma_e>3.7\times10^3$, whereas the QED band requires $\gamma_e\sin\psi>2.3\times10^5$ (O) and $3.1\times10^5$ (X), so that secondaries radiate only in the weak resonant band below $\omega_{c,\gamma}$, and primaries with $\gamma_e\sim10^7$ reach the QED band only for $\sin\psi\gtrsim0.02$. 

A lepton that satisfies Eq.~\eqref{eq:chi_threshold} also emits quantum synchrotron radiation, and the two processes are limits of a single synergic emission~\cite{SchwingerTsaiErber1976, bulanov2019synergic, Jirka2023}. For $\chi_e\gg1$ the synchrotron power is $P_{\rm syn}\simeq0.37\,(\alpha m_e^2c^4/\hbar)\,\chi_e^{2/3}$~\cite{erber1966high, Berestetskii1982}, i.e., $\approx2.4\times10^{13}$ and $2.9\times10^{13}$~erg~s$^{-1}$ at the O and X thresholds, so that $P_{\rm Che}/P_{\rm syn}\lesssim2\times10^{-5}$ (O) and $8\times10^{-6}$ (X), decreasing as $\chi_e^{-2/3}$. Curvature radiation, $P_{\rm curv}=(2/3)e^2c\gamma_e^4/\rho_c^2$, is instead weaker. For the last open field line, $\rho_c\approx(4/3)(Rc/\Omega)^{1/2}\approx9\times10^7\,(P/1\,{\rm s})^{1/2}$~cm with $R=10$~km, and $\gamma_e=10^7$ gives $P_{\rm curv}\approx5\times10^3$~erg~s$^{-1}$ for $P=1$~s and $\approx5\times10^5$~erg~s$^{-1}$ for $P=10$~ms, so the Cherenkov power exceeds it for $\gamma_e\lesssim10^8$. Thus, when allowed, QVCR lies between the two classical channels of pulsar magnetospheres: $P_{\rm syn}\gg P_{\rm Che}\gg P_{\rm curv}$. Therefore, the relevance of the QVCR lies in its signatures, not in the energy budget. A spectrum $dP/d\omega\propto\omega$ that peaks at the cutoff $\hbar\omega_{\max}/\sin\psi$, from MeV in strong fields to GeV in millisecond pulsars, and a linear polarization of $27\%$ along the O mode, fixed by $\kappa_{\rm O}/\kappa_{\rm X}$, add to the signatures of NS vacuum birefringence~\cite{LaiHo2003, Mignani2017, Taverna2022}. For heavier particles, such as protons, the threshold depends only on velocity, while synchrotron emission is suppressed by mass, and QVCR can dominate~\cite{macleod2019cherenkov}.

In laser-electron collisions, Eq.~\eqref{eq:chi_threshold} requires $\gamma_e>2.6\times10^4$ $(-)$ and $3.5\times10^4$ $(+)$ for $\mathcal{E}=10^{-3}$, i.e., beam energies above $\approx13$--$18$~GeV. These exceed the few-GeV laser-wakefield beams of recent strong-field QED experiments~\cite{Cole2018, Poder2018}, but are accessible to conventional accelerators. For $\gamma_e=10^5$ ($\chi_e=200$), nonlinear Compton scattering, the crossed-field counterpart of synchrotron emission, radiates $P_{\rm syn}\approx6\times10^6$~W, so that $P_{\rm Che}/P_{\rm syn}\approx7\times10^{-6}$ and the electron loses most of its energy within $\sim1$~fs. As in the magnetosphere, the Cherenkov component is identified by its spectral thresholds and polarization, and the relativistic reduction of the plasma frequency moves the low-frequency thresholds down to $\sim10^2$~eV.

Our treatment assumes a cold, mono-energetic plasma. A spread in Lorentz factors smooths the narrow structures near $\omega_{c,\gamma}$, and these features, together with cyclotron damping and the anomalous Doppler resonance, require a kinetic description~\cite{AronsBarnard1986, Lyutikov1999}. For $\mathcal{B}\gg1$, the strong-field corrections discussed in Sec.~\ref{subsec:qed_prop} modify the cutoff, hence the power.

\section{Conclusions}
\label{sec:conclusion}

We have studied Cherenkov radiation of ultrarelativistic charged particles in a medium in which the polarized QED vacuum coexists with a magnetized, relativistically streaming electron-positron plasma. In a pair plasma, the medium has two linearly polarized eigenmodes that coincide with the vacuum eigenstates, and the plasma and vacuum responses add within each mode. The plasma alone allows only weak emission below the relativistic gyrofrequency. In the combined medium, the plasma sets the frequency thresholds and, below a critical field that separates millisecond pulsars from canonical pulsars and magnetars, a gap between plasma- and QED-dominated bands, while the QED vacuum sets the radiated power, which is determined by the pair-production cutoff and is insensitive to the field strength, the pitch angle, and the plasma. Emission in the QED band requires a particle quantum parameter well above unity, in both magnetized and crossed-field configurations. Under this condition, QVCR is weaker than quantum synchrotron emission but stronger than curvature radiation. Thus, it is to be identified by its spectral thresholds and partial linear polarization, not by its power.

Natural extensions of this work are a self-consistent description of synergic Cherenkov and synchrotron emission in the QED+plasma medium, the inclusion of strong-field corrections for magnetars, a comparison with resonant inverse Compton scattering~\cite{Thompson2002, Baring2011, Wadiasingh2018}, and the implementation of these processes in particle-in-cell and Monte Carlo codes~\cite{gonoskov2022} for pulsar cascades and laser-electron experiments, as well as polarimetric searches for vacuum birefringence in pulsars and magnetars~\cite{LaiHo2003, Taverna2022}.

\begin{acknowledgments}
T.A.O.G. acknowledges financial support from FAPES (grants No. 039/2023 and 0022/2024). J.G.C. is grateful for support from FAPES (grants No. 1020/2022, 1081/2022, 976/2022, 332/2023), CNPq (306018/2025-0), and FAPESP (grant No. 2021/01089-1).
\end{acknowledgments}

\appendix

\section{Derivation of the dispersion relations}
\label{app:derivation}

\subsection{Geometry and polarization basis}

We take $\vec{B}_0=B_0\hat{z}$ and, without loss of generality, $\vec{k}$ in the $x$-$z$ plane,
\begin{equation}\label{eq:A_geometry}
    \vec{k} = k(\sin\theta\,\hat{x} + \cos\theta\,\hat{z}), \qquad \vec{n} = \frac{c\vec{k}}{\omega} = n(\sin\theta, 0, \cos\theta).
\end{equation}
The two transverse unit polarization vectors are
\begin{align}
    \hat{\epsilon}_\perp &= \frac{\vec{k}\times\vec{B}_0}{|\vec{k}\times\vec{B}_0|} = -\hat{y} \qquad (\text{X mode}), \label{eq:A_eps_perp}\\
    \hat{\epsilon}_\parallel &= \frac{\vec{k}\times(\vec{k}\times\vec{B}_0)}{|\vec{k}\times(\vec{k}\times\vec{B}_0)|} = \cos\theta\,\hat{x}-\sin\theta\,\hat{z} \qquad (\text{O mode}). \label{eq:A_eps_par}
\end{align}
For a plane-wave perturbation, Faraday's law ($\delta\vec{B}=\vec{n}\times\delta\vec{E}$) and the Amp\`ere-Maxwell law ($\delta\vec{D}=-\vec{n}\times\delta\vec{H}$), with $\delta\vec{D}=\bar{\bar{\epsilon}}\cdot\delta\vec{E}$ and $\delta\vec{H}=\bar{\bar{\mu}}^{-1}\cdot\delta\vec{B}$, give Eq.~\eqref{eq:master_wave}. For arbitrary $\delta\vec{E}=(\delta E_x,\delta E_y,\delta E_z)$,
\begin{equation}\label{eq:A_ncrossE}
    \vec{n}\times\delta\vec{E} = n\left(-\cos\theta\,\delta E_y,\; \cos\theta\,\delta E_x-\sin\theta\,\delta E_z,\; \sin\theta\,\delta E_y\right).
\end{equation}

\subsection{Cold magnetized pair plasma at rest}
\label{app:plasma_rest}

For a cold plasma of electrons and positrons with equal densities and masses, the off-diagonal (Hall) contributions of the two species cancel identically, and the plasma does not contribute to the magnetization ($\bar{\bar{\mu}}=\bar{\bar{I}}$). The dielectric tensor is diagonal,
\begin{equation}\label{eq:A_eps_plasma}
    \bar{\bar{\epsilon}}^{\,\rm p} = {\rm diag}\left(\epsilon_1^{\rm p},\epsilon_1^{\rm p},\epsilon_3^{\rm p}\right), \quad \epsilon_1^{\rm p}=1-\frac{\omega_p^2}{\omega^2-\omega_c^2}, \quad \epsilon_3^{\rm p}=1-\frac{\omega_p^2}{\omega^2}.
\end{equation}
Using $\vec{n}\times(\vec{n}\times\delta\vec{E})=\vec{n}(\vec{n}\cdot\delta\vec{E})-n^2\delta\vec{E}$, Eq.~\eqref{eq:master_wave} becomes
\begin{equation}\label{eq:A_plasma_matrix}
    \begin{pmatrix}
    \epsilon_1^{\rm p}-n^2\cos^2\theta & 0 & n^2\sin\theta\cos\theta\\
    0 & \epsilon_1^{\rm p}-n^2 & 0\\
    n^2\sin\theta\cos\theta & 0 & \epsilon_3^{\rm p}-n^2\sin^2\theta
    \end{pmatrix}
    \begin{pmatrix}\delta E_x\\ \delta E_y\\ \delta E_z\end{pmatrix}=0.
\end{equation}
The determinant factorizes as
\begin{equation}\label{eq:A_plasma_det}
\begin{split}
    \left(\epsilon_1^{\rm p}-n^2\right)\Big[&\left(\epsilon_1^{\rm p}-n^2\cos^2\theta\right)\left(\epsilon_3^{\rm p}-n^2\sin^2\theta\right)\\
    &-n^4\sin^2\theta\cos^2\theta\Big]=0.
\end{split}
\end{equation}
The first factor ($\delta E_y\neq0$) gives the X mode, $n_{\rm X}^2=\epsilon_1^{\rm p}$, Eq.~\eqref{eq:disp_X_RL}, for any $\theta$. In the second factor ($\delta E_y=0$) the $n^4$ terms cancel, giving the O mode,
\begin{equation}\label{eq:disp_O_oblique}
    n_{\rm O}^2=\frac{\epsilon_1^{\rm p}\epsilon_3^{\rm p}}{\epsilon_1^{\rm p}\sin^2\theta+\epsilon_3^{\rm p}\cos^2\theta},
\end{equation}
which reduces to $n_{\rm O}^2=\epsilon_3^{\rm p}$ for $\theta=\pi/2$. For a streaming plasma, the same relations hold in the plasma rest frame and are transformed to the laboratory frame through the Doppler-shifted frequency $\Omega$, which gives Eqs.~\eqref{eq:disp_X_RL}--\eqref{eq:disp_O_strong}~\cite{Lyutikov1998, Lyutikov1999}; the perpendicular case is derived explicitly in Appendix~\ref{app:streaming}.

\subsection{Euler-Heisenberg vacuum}
\label{app:EH}

From Eq.~\eqref{eq:EH_lagrangian}, the constitutive relations $\vec{D}=4\pi\,\partial\mathcal{L}/\partial\vec{E}$ and $\vec{H}=-4\pi\,\partial\mathcal{L}/\partial\vec{B}$ read
\begin{align}
    \vec{D} &= \left[1+8\pi\kappa\left(\vec{E}^2-\vec{B}^2\right)\right]\vec{E}+28\pi\kappa\left(\vec{E}\cdot\vec{B}\right)\vec{B}, \label{eq:A_D}\\
    \vec{H} &= \left[1+8\pi\kappa\left(\vec{E}^2-\vec{B}^2\right)\right]\vec{B}-28\pi\kappa\left(\vec{E}\cdot\vec{B}\right)\vec{E}. \label{eq:A_H}
\end{align}
Linearizing around $\vec{E}=\delta\vec{E}$, $\vec{B}=\vec{B}_0+\delta\vec{B}$ and keeping first-order terms,
\begin{align}
    \delta\vec{D} &= \left(1-8\pi\kappa B_0^2\right)\delta\vec{E}+28\pi\kappa\left(\delta\vec{E}\cdot\vec{B}_0\right)\vec{B}_0, \label{eq:A_dD}\\
    \delta\vec{H} &= \left(1-8\pi\kappa B_0^2\right)\delta\vec{B}-16\pi\kappa\left(\delta\vec{B}\cdot\vec{B}_0\right)\vec{B}_0, \label{eq:A_dH}
\end{align}
which, with $\xi\equiv4\pi\kappa B_0^2=\alpha\mathcal{B}^2/(45\pi)$, give the diagonal tensors
\begin{align}
    \bar{\bar{\epsilon}}_{\rm QED} &= {\rm diag}\left(1 - 2\xi, \, 1 - 2\xi, \, 1 + 5\xi\right)\equiv{\rm diag}(\varepsilon_\perp,\varepsilon_\perp,\varepsilon_\parallel), \label{eq:eps_qed_tensor} \\
    \bar{\bar{\mu}}_{\rm QED}^{-1} &= {\rm diag}\left(1 - 2\xi, \, 1 - 2\xi, \, 1 - 6\xi\right)\equiv{\rm diag}(\mu_1,\mu_1,\mu_3). \label{eq:mu_qed_tensor}
\end{align}
The magnetic curl term is
\begin{equation}\label{eq:A_curl}
\begin{split}
    &\vec{n}\times\left[(\bar{\bar{\mu}}_{\rm QED})^{-1}\cdot(\vec{n}\times\delta\vec{E})\right] \\
    &\quad= n^2
    \begin{pmatrix}
    -\mu_1\cos^2\theta\,\delta E_x+\mu_1\sin\theta\cos\theta\,\delta E_z\\
    -\left(\mu_1\cos^2\theta+\mu_3\sin^2\theta\right)\delta E_y\\
    \mu_1\sin\theta\cos\theta\,\delta E_x-\mu_1\sin^2\theta\,\delta E_z
    \end{pmatrix},
\end{split}
\end{equation}
and adding $\bar{\bar{\epsilon}}_{\rm QED}\cdot\delta\vec{E}$ yields a system of the form~\eqref{eq:coupled_matrix} with $\epsilon_{\perp,\parallel}\to\varepsilon_{\perp,\parallel}$. The determinant factorizes into
\begin{equation}\label{eq:A_qed_det}
\begin{split}
    &\left[\varepsilon_\perp-n^2\left(\mu_1\cos^2\theta+\mu_3\sin^2\theta\right)\right]\\
    &\times\left[\varepsilon_\perp\varepsilon_\parallel-n^2\mu_1\left(\varepsilon_\perp\sin^2\theta+\varepsilon_\parallel\cos^2\theta\right)\right]=0.
\end{split}
\end{equation}
For the X mode ($\delta\vec{E}=\delta E_y\hat{y}$),
\begin{equation}\label{eq:A_nX_qed}
    n_{\rm X}^2(\theta)=\frac{1-2\xi}{1-2\xi-4\xi\sin^2\theta}\simeq1+4\xi\sin^2\theta=1+\kappa_{\rm X}\mathcal{B}^2\sin^2\theta,
\end{equation}
and for the O mode ($\delta\vec{E}$ in the $\vec{k}$-$\vec{B}_0$ plane), using $\varepsilon_\perp/\mu_1=1$,
\begin{equation}\label{eq:A_nO_qed}
    n_{\rm O}^2(\theta)=\frac{1+5\xi}{1+5\xi-7\xi\sin^2\theta}\simeq1+7\xi\sin^2\theta=1+\kappa_{\rm O}\mathcal{B}^2\sin^2\theta.
\end{equation}
Three limits follow. (A) For $\theta=0$, $n_{\rm X}=n_{\rm O}=1$: waves propagating along the field lines experience no vacuum birefringence ($\chi_\gamma\propto|\vec{k}\times\vec{B}_0|=0$). (B) For $\theta=\pi/2$, Eqs.~\eqref{eq:A_nX_qed} and \eqref{eq:A_nO_qed} give Eq.~\eqref{eq:npar}, with $\kappa_{\rm O}\mathcal{B}^2=7\xi$ and $\kappa_{\rm X}\mathcal{B}^2=4\xi$. (C) For arbitrary $\theta$, both modes depend only on the field component perpendicular to $\vec{k}$, $\mathcal{B}_\perp=\mathcal{B}\sin\theta$, consistent with Eq.~\eqref{eq:qed_disp}.

\subsection{Combined QED vacuum and pair plasma at rest}
\label{app:combined}

In the coupled medium the electric susceptibilities add, $\bar{\bar{\epsilon}}_{\rm tot} = \bar{\bar{I}} + \bar{\bar{\chi}}_p + \bar{\bar{\chi}}_{e,{\rm QED}}$, while the inverse permeability is that of the QED vacuum. For a plasma at rest, $\bar{\bar{\epsilon}}_{\rm tot}=\text{diag}(\epsilon_\perp, \epsilon_\perp, \epsilon_\parallel)$ with
\begin{equation}\label{eq:eps_perp_tot}
    \epsilon_\perp = 1 - \frac{\omega_p^2}{\omega^2 - \omega_c^2} - 2\xi, \qquad \epsilon_\parallel = 1 - \frac{\omega_p^2}{\omega^2} + 5\xi,
\end{equation}
and Eq.~\eqref{eq:master_wave} gives the algebraic system
\begin{widetext}
\begin{equation}\label{eq:coupled_matrix}
    \begin{pmatrix}
        \epsilon_{\perp} - n^2\mu_1\cos^2\theta & 0 & n^2\mu_1\sin\theta\cos\theta \\[4pt]
        0 & \epsilon_{\perp} - n^2\left(\mu_1\cos^2\theta + \mu_3\sin^2\theta\right) & 0 \\[4pt]
        n^2\mu_1\sin\theta\cos\theta & 0 & \epsilon_{\parallel} - n^2\mu_1\sin^2\theta
    \end{pmatrix}
    \begin{pmatrix}
        \delta E_x \\ \delta E_y \\ \delta E_z
    \end{pmatrix} = 0.
\end{equation}
\end{widetext}
Because the Hall terms vanish in a symmetric pair plasma, the $(yy)$ component decouples from the $(x,z)$ block for any $\theta$, the eigenmodes are linearly polarized, and
\begin{align}
    n_{\rm X}^2(\omega, \theta) &= \frac{\epsilon_\perp}{\mu_1\cos^2\theta + \mu_3\sin^2\theta}, \label{eq:nX_coupled_oblique} \\
    n_{\rm O}^2(\omega, \theta) &= \frac{\epsilon_\perp\,\epsilon_\parallel}{\mu_1\left(\epsilon_\perp\sin^2\theta + \epsilon_\parallel\cos^2\theta\right)}. \label{eq:nO_coupled_oblique}
\end{align}
To leading order in $\xi$ (neglecting the cross terms $\xi\,\omega_p^2/(\omega^2-\omega_c^2)$), Eq.~\eqref{eq:nX_coupled_oblique} gives $n_{\rm X}^2=1-\omega_p^2/(\omega^2-\omega_c^2)+\kappa_{\rm X}\mathcal{B}^2\sin^2\theta$. For $\theta=0$, Eq.~\eqref{eq:nO_coupled_oblique} gives, besides the Langmuir oscillation $\epsilon_\parallel=0$, the electromagnetic root $n_{\rm O}^2=\epsilon_\perp/\mu_1$, degenerate with $n_{\rm X}^2(\omega,0)$: along the field lines the R and L waves of a pair plasma have the same index, $n_{\rm R}^2=n_{\rm L}^2=1-\omega_p^2/(\omega^2-\omega_c^2)$, and the QED birefringence vanishes, so that there is no Faraday rotation. For $\theta=\pi/2$,
\begin{equation}\label{eq:A_nO_perp}
    n_{\rm O}^2\left(\omega,\tfrac{\pi}{2}\right)=\frac{\epsilon_\parallel}{\mu_1}\simeq1-\frac{\omega_p^2}{\omega^2}+\kappa_{\rm O}\mathcal{B}^2.
\end{equation}
To first order in $\xi$, Eq.~\eqref{eq:coupled_matrix} is equivalent to the cold-plasma dispersion relation of Brodin \textit{et al.}~\cite{Brodin2006} for a symmetric pair plasma: with their parameter $\xi_{\rm B}=\xi/2$, their modes for $\omega\ll\omega_c$ and $\theta=\pi/2$ reduce to $n_{\rm X}^2-1\simeq\kappa_{\rm X}\mathcal{B}^2+1/\sigma$ and $n_{\rm O}^2-1\simeq\kappa_{\rm O}\mathcal{B}^2-\omega_p^2/\omega^2$.

\subsection{Streaming pair plasma and QED vacuum}
\label{app:streaming}

We let both species stream along $\vec{B}_0=B_0\hat{z}$ with velocity $\vec{v}_0=\beta_0c\,\hat{z}$ and Lorentz factor $\gamma_0$ (laboratory density $n_s$, charge $q_s=\pm e$), and consider $\vec{k}=k\hat{x}\perp\vec{B}_0$, so that $d/dt=-i\omega$ for the linear perturbations. With $\delta\vec{p}=\gamma_0m_e\delta\vec{v}_\perp+\gamma_0^3m_e\delta v_z\hat{z}$ and $\delta\vec{B}=\vec{n}\times\delta\vec{E}$, the force $q_s(\delta\vec{E}+\vec{v}_0\times\delta\vec{B}/c+\delta\vec{v}\times\vec{B}_0/c)$ gives
\begin{align}
    -i\omega\gamma_0m_e\,\delta v_x &= q_s\left(\delta E_x+n\beta_0\,\delta E_z\right)+\frac{q_sB_0}{c}\,\delta v_y, \label{eq:A_str_x}\\
    -i\omega\gamma_0m_e\,\delta v_y &= q_s\,\delta E_y-\frac{q_sB_0}{c}\,\delta v_x, \label{eq:A_str_y}\\
    -i\omega\gamma_0^3m_e\,\delta v_z &= q_s\,\delta E_z, \label{eq:A_str_z}
\end{align}
where $n\beta_0\delta E_z$ comes from $\vec{v}_0\times\delta\vec{B}$. The current $\delta\vec{J}=\sum_sq_s\left(n_s\delta\vec{v}_s+\delta n_s\vec{v}_0\right)$ includes the convected density perturbation $\delta n_s=n_sk\,\delta v_{x,s}/\omega$. The gyrotropic terms are odd in $q_s$ and cancel between electrons and positrons, and $\bar{\bar{\epsilon}}=\bar{\bar{I}}+4\pi i\bar{\bar{\sigma}}/\omega$ becomes
\begin{equation}\label{eq:A_str_eps}
\begin{split}
    &\epsilon_{xx}=\epsilon_{yy}=1+\chi, \qquad \epsilon_{xz}=\epsilon_{zx}=n\beta_0\chi, \\
    &\epsilon_{zz}=1-\frac{\omega_{p,\parallel}^2}{\omega^2}+n^2\beta_0^2\chi, \qquad \chi\equiv-\frac{\omega_{p,\perp}^2}{\omega^2-\omega_{c,\gamma}^2},
\end{split}
\end{equation}
with $\omega_{p,\perp}$, $\omega_{p,\parallel}$ and $\omega_{c,\gamma}$ defined in Eq.~\eqref{eq:omega_rel_def}. For a distribution of Lorentz factors, $\chi$, $\beta_0\chi$ and $\beta_0^2\chi$ are replaced by their averages over the particles, and $\omega_{p,\parallel}^2=\omega_p^2\langle\gamma^{-3}\rangle$. Adding the QED tensors~\eqref{eq:eps_qed_tensor}--\eqref{eq:mu_qed_tensor}, the X mode ($\delta\vec{E}=\delta E_y\hat{y}$) decouples,
\begin{equation}\label{eq:A_str_X}
    n_{\rm X}^2-1=\frac{\chi+4\xi}{1-6\xi},
\end{equation}
while the $x$ and $z$ components give $\epsilon_{xx}\delta E_x+\epsilon_{xz}\delta E_z=0$ and $(\epsilon_{zz}-n^2\mu_1)\delta E_z+\epsilon_{zx}\delta E_x=0$. Eliminating $\delta E_x$,
\begin{equation}\label{eq:A_str_O}
    n_{\rm O}^2-1=\frac{7\xi-\omega_{p,\parallel}^2/\omega^2+\mathcal{C}}{1-2\xi-\mathcal{C}}, \qquad \mathcal{C}=\frac{\beta_0^2\chi\,(1-2\xi)}{1+\chi-2\xi}.
\end{equation}
Equations~\eqref{eq:A_str_X} and \eqref{eq:A_str_O} are written in terms of $n^2-1$ to avoid numerical cancellation, since the relevant values can be as small as $10^{-20}$. To leading order in $\xi$ and $\chi$ they reduce to Eq.~\eqref{eq:disp_X_rel} and Eqs.~\eqref{eq:nX_perp_qed}--\eqref{eq:nO_perp_qed}. For oblique propagation we use the fact that a boost along $\vec{B}_0$ leaves the background field, and hence the QED vacuum response, unchanged: the combined dispersion relation is Eq.~\eqref{eq:coupled_matrix} in the plasma rest frame, and evaluating it at the rest-frame frequency $\omega'=\gamma_0\Omega$, with the invariants $\omega^2-k^2c^2$ and $k_\perp=k\sin\theta$, gives Eqs.~\eqref{eq:nX_rel_qed}--\eqref{eq:nO_rel_qed} to leading order~\cite{Lyutikov1998, Lyutikov1999}. We verified Eq.~\eqref{eq:A_str_O} in three limits: (i) for $\gamma_0=1$ it reduces to Eq.~\eqref{eq:A_nO_perp}; (ii) for $B_0\to0$ it gives $n_{\rm O}^2=1-\omega_{p,\perp}^2/\omega^2$, the result of Lorentz-transforming the rest-frame relation; and (iii) for $B_0\to\infty$ it gives $n_{\rm O}^2=1-\omega_{p,\parallel}^2/\omega^2$, the strong-field relation of Refs.~\cite{AronsBarnard1986, Philippov2020}. For finite $B_0$ it coincides numerically with the oblique rest-frame relation~\eqref{eq:disp_O_oblique} evaluated at the Lorentz-transformed frequency $\gamma_0\omega$ and wave vector. Finally, the O eigenvector acquires a longitudinal component, $\delta E_x/\delta E_z=-n\beta_0\chi/(1+\chi-2\xi)$, of order $\omega_{p,\perp}^2/|\omega^2-\omega_{c,\gamma}^2|\ll1$ away from the resonance.

\section{Polarization eigenstates and overlap functions}
\label{app:polarization_overlap}

In a strong field the quantum vacuum is birefringent, and the classical Cherenkov field can propagate only through its projections onto the two polarization eigenstates of the medium~\cite{macleod2019cherenkov}. In covariant form, the polarization four-vectors that diagonalize the vacuum polarization tensor in a constant external field $F^{\mu\nu}$ are
\begin{equation}\label{eq:B_cov}
    e_{(+)}^\mu \propto F^{\mu\nu}k_\nu, \qquad e_{(-)}^\mu \propto \tilde{F}^{\mu\nu}k_\nu,
\end{equation}
with refractive indices determined by $\lambda_+/4=\lambda_-/7=\alpha/(90\pi E_S^2)$ in the notation of Ref.~\cite{macleod2019cherenkov}. Their temporal components are $e^0_{(+)}\propto\vec{k}\cdot\vec{E}_0$ and $e^0_{(-)}\propto-\vec{k}\cdot\vec{B}_0$. For a pure magnetic background, $e^0_{(+)}$ vanishes and the spatial vector is $\hat{\epsilon}_{(+)}=\vec{k}\times\vec{B}_0/|\vec{k}\times\vec{B}_0|=-\hat{y}$. The vector $e^\mu_{(-)}$ has a non-zero temporal component, which is removed by the gauge shift $e'^\mu=e^\mu+C\,k^\mu$ to the Weyl (temporal) gauge ($A^0=0$)~\cite{macleod2019cherenkov}; its transverse spatial part is $\hat{\epsilon}_{(-)}=\vec{k}\times(\vec{k}\times\vec{B}_0)/|\vec{k}\times(\vec{k}\times\vec{B}_0)|=\cos\theta\,\hat{x}-\sin\theta\,\hat{z}$. Comparing with Eqs.~\eqref{eq:A_eps_perp}--\eqref{eq:A_eps_par},
\begin{equation}\label{eq:B_identification}
    \hat{\epsilon}_{(+)} \equiv \hat{\epsilon}_{\rm X}, \qquad \hat{\epsilon}_{(-)} \equiv \hat{\epsilon}_{\rm O},
\end{equation}
so the QED eigenstates coincide with the eigenmodes of the cold pair plasma, and $\lambda_+$ ($\lambda_-$) corresponds to $\kappa_{\rm X}$ ($\kappa_{\rm O}$).

To obtain the power carried by each mode, consider a particle moving with velocity $\vec{v}_e=\beta_ec\,\hat{x}$ perpendicular to $\vec{B}_0=B_0\hat{z}$. The Cherenkov wave vectors lie on a cone of half-angle $\theta_{\rm Che}$ around $\hat{x}$,
\begin{equation}\label{eq:B_cone}
    \hat{k}=\cos\theta_{\rm Che}\,\hat{x}+\sin\theta_{\rm Che}\left(\cos\phi\,\hat{y}+\sin\phi\,\hat{z}\right),
\end{equation}
where $\phi$ is the azimuth. In an isotropic medium, the radiation field is polarized along the projection of $\vec{v}_e$ perpendicular to $\hat{k}$,
\begin{equation}\label{eq:B_eps0}
    \hat{\epsilon}_0=\frac{\hat{x}-(\hat{k}\cdot\hat{x})\hat{k}}{|\hat{x}-(\hat{k}\cdot\hat{x})\hat{k}|}=\sin\theta_{\rm Che}\,\hat{x}-\cos\theta_{\rm Che}\left(\cos\phi\,\hat{y}+\sin\phi\,\hat{z}\right).
\end{equation}
Using $\hat{\epsilon}_{\rm X}\propto\hat{k}\times\hat{z}$ and $\hat{\epsilon}_{\rm O}\propto\hat{k}(\hat{k}\cdot\hat{z})-\hat{z}$, both with norm $(1-\sin^2\theta_{\rm Che}\sin^2\phi)^{1/2}$, the overlap functions are~\cite{macleod2019cherenkov}
\begin{align}
    \left|\hat{\epsilon}_0\cdot\hat{\epsilon}_{\rm X}\right|^2 &= \frac{\cos^2\phi}{1-\sin^2\theta_{\rm Che}\sin^2\phi}, \label{eq:B_overlap_X}\\
    \left|\hat{\epsilon}_0\cdot\hat{\epsilon}_{\rm O}\right|^2 &= \frac{\cos^2\theta_{\rm Che}\sin^2\phi}{1-\sin^2\theta_{\rm Che}\sin^2\phi}, \label{eq:B_overlap_O}
\end{align}
which satisfy the sum rule $|\hat{\epsilon}_0\cdot\hat{\epsilon}_{\rm X}|^2+|\hat{\epsilon}_0\cdot\hat{\epsilon}_{\rm O}|^2=1$ for every $\phi$. Corrections from the anisotropy of the cone angle are of order $\kappa\mathcal{B}^2$ and are neglected.

The power radiated per unit frequency and azimuth into each mode is~\cite{macleod2019cherenkov}
\begin{equation}\label{eq:B_d2P}
    \frac{d^2P_{\rm Che}^{\rm O,X}}{d\omega\,d\phi}=\frac{\alpha\hbar}{2\pi}\left|\hat{\epsilon}_0\cdot\hat{\epsilon}_{\rm O,X}\right|^2\omega\sin^2\theta_{\rm Che}^{\rm O,X},
\end{equation}
which, summed over both modes and integrated over $\phi$, reproduces the Frank-Tamm result $dP/d\omega=\alpha\hbar\,\omega\sin^2\theta_{\rm Che}$. In the Heaviside-Lorentz units of Ref.~\cite{macleod2019cherenkov}, the prefactor reads $e^2/(8\pi^2)$ with $e^2=4\pi\alpha$. The azimuthal integrals are exact,
\begin{equation}\label{eq:B_fractions}
\begin{split}
    \frac{1}{2\pi}\int_0^{2\pi}\!\!\left|\hat{\epsilon}_0\cdot\hat{\epsilon}_{\rm X}\right|^2 d\phi&=\frac{1}{1+\cos\theta_{\rm Che}}, \\
    \frac{1}{2\pi}\int_0^{2\pi}\!\!\left|\hat{\epsilon}_0\cdot\hat{\epsilon}_{\rm O}\right|^2 d\phi&=\frac{\cos\theta_{\rm Che}}{1+\cos\theta_{\rm Che}},
\end{split}
\end{equation}
and both fractions tend to $1/2$ for $\theta_{\rm Che}\ll1$. Each mode therefore carries one half of the isotropic Cherenkov power, which gives Eq.~\eqref{eq:power_spectrum},
\begin{equation}\label{eq:B_result}
    \frac{dP_{\rm Che}^{\rm O,X}}{d\omega}\simeq\frac{\alpha\hbar}{2}\,\omega\sin^2\theta_{\rm Che}^{\rm O,X},
\end{equation}
with $\sin^2\theta_{\rm Che}^{\rm O,X}$ given by Eq.~\eqref{eq:power_spectrum}. Since the pair-plasma eigenvectors coincide with $\hat{\epsilon}_{(\pm)}$, Eq.~\eqref{eq:B_result} holds without mode mixing in the coupled QED+plasma medium, with the plasma entering only through $\gamma_{\rm ph}^{\rm O,X}(\omega)$. For a streaming plasma, the small longitudinal component of the O eigenvector (Appendix~\ref{app:streaming}) modifies the overlap functions only at order $\omega_{p,\perp}^2/|\omega^2-\omega_{c,\gamma}^2|$, which is negligible except near the resonance.

\bibliographystyle{apsrev4-2}
\bibliography{biblio}

@article{Cherenkov1934,
  author  = {Cherenkov, P. A.},
  title   = {Visible emission of clean liquids by action of $\gamma$ radiation},
  journal = {Dokl. Akad. Nauk SSSR},
  volume  = {2},
  pages   = {451},
  year    = {1934}
}

@article{Vavilov1934,
  author  = {Vavilov, S. I.},
  title   = {On the possible causes of blue $\gamma$-glow of liquids},
  journal = {Dokl. Akad. Nauk SSSR},
  volume  = {2},
  pages   = {457},
  year    = {1934}
}

@article{TammFrank1937,
  author  = {Frank, I. M. and Tamm, I. E.},
  title   = {Coherent visible radiation of fast electrons passing through matter},
  journal = {Dokl. Akad. Nauk SSSR},
  volume  = {14},
  pages   = {109},
  year    = {1937}
}

@book{Ginzburg1979,
  author    = {Ginzburg, V. L.},
  title     = {Theoretical Physics and Astrophysics},
  publisher = {Pergamon Press},
  address   = {Oxford},
  year      = {1979}
}

@article{Ginzburg-Tsytovich1979,
  author  = {Ginzburg, V. L. and Tsytovich, V. N.},
  title   = {Several problems of the theory of transition radiation and transition scattering},
  journal = {Phys. Rep.},
  volume  = {49},
  pages   = {1},
  year    = {1979}
}

@article{Ginzburg1996,
  author  = {Ginzburg, V. L.},
  title   = {Radiation by uniformly moving sources ({V}avilov-{C}herenkov effect, transition radiation, and other phenomena)},
  journal = {Phys. Usp.},
  volume  = {39},
  pages   = {973},
  year    = {1996}
}

@article{heisenberg1936,
  author  = {Heisenberg, W. and Euler, H.},
  title   = {Folgerungen aus der {D}iracschen {T}heorie des {P}ositrons},
  journal = {Z. Phys.},
  volume  = {98},
  pages   = {714},
  year    = {1936},
  doi     = {10.1007/BF01343663}
}

@article{schwinger1951,
  author  = {Schwinger, J.},
  title   = {On gauge invariance and vacuum polarization},
  journal = {Phys. Rev.},
  volume  = {82},
  pages   = {664},
  year    = {1951},
  doi     = {10.1103/PhysRev.82.664}
}

@phdthesis{Toll1952,
  author = {Toll, J. S.},
  title  = {The dispersion relation for light and its application to problems involving electron pairs},
  school = {Princeton University},
  year   = {1952}
}

@book{Akhiezer1965,
  author    = {Akhiezer, A. I. and Berestetskii, V. B.},
  title     = {Quantum Electrodynamics},
  publisher = {Interscience Publishers},
  address   = {New York},
  year      = {1965}
}

@article{BialynickaBirula1970,
  author  = {Bialynicka-Birula, Z. and Bialynicki-Birula, I.},
  title   = {Nonlinear effects in quantum electrodynamics. {P}hoton propagation and photon splitting in an external field},
  journal = {Phys. Rev. D},
  volume  = {2},
  pages   = {2341},
  year    = {1970},
  doi     = {10.1103/PhysRevD.2.2341}
}

@article{Adler1971,
  author  = {Adler, S. L.},
  title   = {Photon splitting and photon dispersion in a strong magnetic field},
  journal = {Ann. Phys. (N.Y.)},
  volume  = {67},
  pages   = {599},
  year    = {1971}
}

@article{RITUS1972,
  author  = {Ritus, V. I.},
  title   = {Vacuum polarization correction to elastic electron and muon scattering in an intense field and pair electro- and muoproduction},
  journal = {Nucl. Phys. B},
  volume  = {44},
  pages   = {236},
  year    = {1972}
}

@article{TsaiErber1975,
  author  = {Tsai, W.-Y. and Erber, T.},
  title   = {Propagation of photons in homogeneous magnetic fields: Index of refraction},
  journal = {Phys. Rev. D},
  volume  = {12},
  pages   = {1132},
  year    = {1975},
  doi     = {10.1103/PhysRevD.12.1132}
}

@book{Berestetskii1982,
  author    = {Berestetskii, V. B. and Lifshitz, E. M. and Pitaevskii, L. P.},
  title     = {Quantum Electrodynamics},
  publisher = {Pergamon Press},
  address   = {Oxford},
  year      = {1982}
}

@article{ritus1985,
  author  = {Ritus, V. I.},
  title   = {Quantum effects of the interaction of elementary particles with an intense electromagnetic field},
  journal = {J. Sov. Laser Res.},
  volume  = {6},
  pages   = {497},
  year    = {1985}
}

@article{HeylHernquist1997,
  author  = {Heyl, J. S. and Hernquist, L.},
  title   = {Birefringence and dichroism of the {QED} vacuum},
  journal = {J. Phys. A},
  volume  = {30},
  pages   = {6485},
  year    = {1997}
}

@article{Heinzl2006,
  author  = {Heinzl, T. and Liesfeld, B. and Amthor, K.-U. and Schwoerer, H. and Sauerbrey, R. and Wipf, A.},
  title   = {On the observation of vacuum birefringence},
  journal = {Opt. Commun.},
  volume  = {267},
  pages   = {318},
  year    = {2006},
  doi     = {10.1016/j.optcom.2006.06.053}
}

@article{Marklund2006,
  author  = {Marklund, M. and Shukla, P. K.},
  title   = {Nonlinear collective effects in photon-photon and photon-plasma interactions},
  journal = {Rev. Mod. Phys.},
  volume  = {78},
  pages   = {591},
  year    = {2006},
  doi     = {10.1103/RevModPhys.78.591}
}

@article{Ruffini2010,
  author  = {Ruffini, R. and Vereshchagin, G. and Xue, S.-S.},
  title   = {Electron-positron pairs in physics and astrophysics: From heavy nuclei to black holes},
  journal = {Phys. Rep.},
  volume  = {487},
  pages   = {1},
  year    = {2010},
  doi     = {10.1016/j.physrep.2009.10.004}
}

@article{DiPiazza2012,
  author  = {Di Piazza, A. and M\"uller, C. and Hatsagortsyan, K. Z. and Keitel, C. H.},
  title   = {Extremely high-intensity laser interactions with fundamental quantum systems},
  journal = {Rev. Mod. Phys.},
  volume  = {84},
  pages   = {1177},
  year    = {2012},
  doi     = {10.1103/RevModPhys.84.1177}
}

@article{Battesti2013,
  author  = {Battesti, R. and Rizzo, C.},
  title   = {Magnetic and electric properties of a quantum vacuum},
  journal = {Rep. Prog. Phys.},
  volume  = {76},
  pages   = {016401},
  year    = {2013},
  doi     = {10.1088/0034-4885/76/1/016401}
}

@article{Pegoraro2019,
  author  = {Pegoraro, F. and Bulanov, S. V.},
  title   = {Hodograph solutions of the wave equation of nonlinear electrodynamics in the quantum vacuum},
  journal = {Phys. Rev. D},
  volume  = {100},
  pages   = {036004},
  year    = {2019},
  doi     = {10.1103/PhysRevD.100.036004}
}

@article{gonoskov2022,
  author  = {Gonoskov, A. and Blackburn, T. G. and Marklund, M. and Bulanov, S. S.},
  title   = {Charged particle motion and radiation in strong electromagnetic fields},
  journal = {Rev. Mod. Phys.},
  volume  = {94},
  pages   = {045001},
  year    = {2022},
  doi     = {10.1103/RevModPhys.94.045001}
}

@article{Fedotov2023,
  author  = {Fedotov, A. and Ilderton, A. and Karbstein, F. and King, B. and Seipt, D. and Taya, H. and Torgrimsson, G.},
  title   = {Advances in {QED} with intense background fields},
  journal = {Phys. Rep.},
  volume  = {1010},
  pages   = {1},
  year    = {2023}
}

@article{erber1966high,
  author  = {Erber, T.},
  title   = {High-energy electromagnetic conversion processes in intense magnetic fields},
  journal = {Rev. Mod. Phys.},
  volume  = {38},
  pages   = {626},
  year    = {1966},
  doi     = {10.1103/RevModPhys.38.626}
}

@article{SchwingerTsaiErber1976,
  author  = {Schwinger, J. and Tsai, W.-y. and Erber, T.},
  title   = {Classical and quantum theory of synergic synchrotron-{\v{C}}erenkov radiation},
  journal = {Ann. Phys. (N.Y.)},
  volume  = {96},
  pages   = {303},
  year    = {1976}
}

@article{dremin2002cherenkov,
  author  = {Dremin, I. M.},
  title   = {Cherenkov radiation and pair production by particles traversing laser beams},
  journal = {JETP Lett.},
  volume  = {76},
  pages   = {151},
  year    = {2002},
  doi     = {10.1134/1.1514758}
}

@article{Marklund2005NJP,
  author  = {Marklund, M. and Brodin, G. and Stenflo, L. and Shukla, P. K.},
  title   = {Cherenkov radiation in a photon gas},
  journal = {New J. Phys.},
  volume  = {7},
  pages   = {70},
  year    = {2005},
  doi     = {10.1088/1367-2630/7/1/070}
}

@article{Altschul2007PRD,
  author  = {Altschul, B.},
  title   = {{C}erenkov radiation in a {L}orentz-violating and birefringent vacuum},
  journal = {Phys. Rev. D},
  volume  = {75},
  pages   = {105003},
  year    = {2007},
  doi     = {10.1103/PhysRevD.75.105003}
}

@article{Altschul2007PRL,
  author  = {Altschul, B.},
  title   = {Vacuum {C}erenkov radiation in {L}orentz-violating theories without {CPT} violation},
  journal = {Phys. Rev. Lett.},
  volume  = {98},
  pages   = {041603},
  year    = {2007},
  doi     = {10.1103/PhysRevLett.98.041603}
}

@article{macleod2019cherenkov,
  author  = {Macleod, A. J. and Noble, A. and Jaroszynski, D. A.},
  title   = {Cherenkov radiation from the quantum vacuum},
  journal = {Phys. Rev. Lett.},
  volume  = {122},
  pages   = {161601},
  year    = {2019},
  doi     = {10.1103/PhysRevLett.122.161601}
}

@article{bulanov2019synergic,
  author  = {Bulanov, S. V. and Sasorov, P. V. and Bulanov, S. S. and Korn, G.},
  title   = {Synergic {C}herenkov-{C}ompton radiation},
  journal = {Phys. Rev. D},
  volume  = {100},
  pages   = {016012},
  year    = {2019},
  doi     = {10.1103/PhysRevD.100.016012}
}

@article{Jirka2023,
  author  = {Jirka, M. and Sasorov, P. and Bulanov, S. V.},
  title   = {Radiation from a polarized vacuum in a laser-particle collision},
  journal = {Phys. Rev. A},
  volume  = {107},
  pages   = {052805},
  year    = {2023},
  doi     = {10.1103/PhysRevA.107.052805}
}

@article{LaiHo2002,
  author  = {Lai, D. and Ho, W. C. G.},
  title   = {Resonant conversion of photon modes due to vacuum polarization in a magnetized plasma: Implications for {X}-ray emission from magnetars},
  journal = {Astrophys. J.},
  volume  = {566},
  pages   = {373},
  year    = {2002}
}

@article{LaiHo2003,
  author  = {Lai, D. and Ho, W. C. G.},
  title   = {Polarized {X}-ray emission from magnetized neutron stars: Signature of strong-field vacuum polarization},
  journal = {Phys. Rev. Lett.},
  volume  = {91},
  pages   = {071101},
  year    = {2003},
  doi     = {10.1103/PhysRevLett.91.071101}
}

@article{Brodin2006,
  author  = {Brodin, G. and Marklund, M. and Stenflo, L. and Shukla, P. K.},
  title   = {Dispersion relation for electromagnetic wave propagation in a strongly magnetized plasma},
  journal = {New J. Phys.},
  volume  = {8},
  pages   = {16},
  year    = {2006},
  doi     = {10.1088/1367-2630/8/1/016}
}

@article{goldreich1969,
  author  = {Goldreich, P. and Julian, W. H.},
  title   = {Pulsar electrodynamics},
  journal = {Astrophys. J.},
  volume  = {157},
  pages   = {869},
  year    = {1969},
  doi     = {10.1086/150119}
}

@article{OstrikerGunn1969,
  author  = {Ostriker, J. P. and Gunn, J. E.},
  title   = {On the nature of pulsars. {I}. {T}heory},
  journal = {Astrophys. J.},
  volume  = {157},
  pages   = {1395},
  year    = {1969},
  doi     = {10.1086/150160}
}

@article{Sturrock1971,
  author  = {Sturrock, P. A.},
  title   = {A model of pulsars},
  journal = {Astrophys. J.},
  volume  = {164},
  pages   = {529},
  year    = {1971}
}

@article{RudermanSutherland1975,
  author  = {Ruderman, M. A. and Sutherland, P. G.},
  title   = {Theory of pulsars: Polar gaps, sparks, and coherent microwave radiation},
  journal = {Astrophys. J.},
  volume  = {196},
  pages   = {51},
  year    = {1975}
}

@article{AronsBarnard1986,
  author  = {Arons, J. and Barnard, J. J.},
  title   = {Wave propagation in pulsar magnetospheres: Dispersion relations and normal modes of plasmas in superstrong magnetic fields},
  journal = {Astrophys. J.},
  volume  = {302},
  pages   = {120},
  year    = {1986},
  doi     = {10.1086/163978}
}

@article{ChenRuderman1993,
  author  = {Chen, K. and Ruderman, M.},
  title   = {Pulsar death lines and death valley},
  journal = {Astrophys. J.},
  volume  = {402},
  pages   = {264},
  year    = {1993}
}

@article{Lyutikov1998,
  author  = {Lyutikov, M.},
  title   = {Waves in a one-dimensional magnetized relativistic pair plasma},
  journal = {Mon. Not. R. Astron. Soc.},
  volume  = {293},
  pages   = {447},
  year    = {1998},
  doi     = {10.1046/j.1365-8711.1998.01154.x}
}

@article{Lyutikov1999,
  author  = {Lyutikov, M.},
  title   = {Beam instabilities in a magnetized pair plasma},
  journal = {J. Plasma Phys.},
  volume  = {62},
  pages   = {65},
  year    = {1999},
  doi     = {10.1017/S0022377899007837}
}

@article{MichelLi1999,
  author  = {Michel, F. C. and Li, H.},
  title   = {Electrodynamics of neutron stars},
  journal = {Phys. Rep.},
  volume  = {318},
  pages   = {227},
  year    = {1999}
}

@article{Thompson2002,
  author  = {Thompson, C. and Lyutikov, M. and Kulkarni, S. R.},
  title   = {Electrodynamics of magnetars: Implications for the persistent {X}-ray emission and spin-down of the soft gamma repeaters and anomalous {X}-ray pulsars},
  journal = {Astrophys. J.},
  volume  = {574},
  pages   = {332},
  year    = {2002}
}

@book{LorimerKramer2005,
  author    = {Lorimer, D. R. and Kramer, M.},
  title     = {Handbook of Pulsar Astronomy},
  publisher = {Cambridge University Press},
  address   = {Cambridge},
  year      = {2005}
}

@article{HardingLai2006,
  author  = {Harding, A. K. and Lai, D.},
  title   = {Physics of strongly magnetized neutron stars},
  journal = {Rep. Prog. Phys.},
  volume  = {69},
  pages   = {2631},
  year    = {2006}
}

@article{Baring2011,
  author  = {Baring, M. G. and Wadiasingh, Z. and Gonthier, P. L.},
  title   = {Cooling rates for relativistic electrons undergoing {C}ompton scattering in strong magnetic fields},
  journal = {Astrophys. J.},
  volume  = {733},
  pages   = {61},
  year    = {2011},
  doi     = {10.1088/0004-637X/733/1/61}
}

@article{KaspiBeloborodov2017,
  author  = {Kaspi, V. M. and Beloborodov, A. M.},
  title   = {Magnetars},
  journal = {Annu. Rev. Astron. Astrophys.},
  volume  = {55},
  pages   = {261},
  year    = {2017}
}

@article{Mignani2017,
  author  = {Mignani, R. P. and Testa, V. and Gonz\'alez Caniulef, D. and Taverna, R. and Turolla, R. and Zane, S. and Wu, K.},
  title   = {Evidence for vacuum birefringence from the first optical-polarimetry measurement of the isolated neutron star {RX J1856.5$-$3754}},
  journal = {Mon. Not. R. Astron. Soc.},
  volume  = {465},
  pages   = {492},
  year    = {2017},
  doi     = {10.1093/mnras/stw2798}
}

@article{Wadiasingh2018,
  author  = {Wadiasingh, Z. and Baring, M. G. and Gonthier, P. L. and Harding, A. K.},
  title   = {Resonant inverse {C}ompton scattering spectra from highly magnetized neutron stars},
  journal = {Astrophys. J.},
  volume  = {854},
  pages   = {98},
  year    = {2018},
  doi     = {10.3847/1538-4357/aaa460}
}

@article{timokhin2019,
  author  = {Timokhin, A. N. and Harding, A. K.},
  title   = {On the maximum pair multiplicity of pulsar cascades},
  journal = {Astrophys. J.},
  volume  = {871},
  pages   = {12},
  year    = {2019},
  doi     = {10.3847/1538-4357/aaf050}
}

@article{Philippov2020,
  author  = {Philippov, A. and Timokhin, A. and Spitkovsky, A.},
  title   = {Origin of pulsar radio emission},
  journal = {Phys. Rev. Lett.},
  volume  = {124},
  pages   = {245101},
  year    = {2020},
  doi     = {10.1103/PhysRevLett.124.245101}
}

@article{Taverna2022,
  author  = {Taverna, R. and others},
  title   = {Polarized x-rays from a magnetar},
  journal = {Science},
  volume  = {378},
  pages   = {646},
  year    = {2022}
}

@article{Mourou2006,
  author  = {Mourou, G. A. and Tajima, T. and Bulanov, S. V.},
  title   = {Optics in the relativistic regime},
  journal = {Rev. Mod. Phys.},
  volume  = {78},
  pages   = {309},
  year    = {2006},
  doi     = {10.1103/RevModPhys.78.309}
}

@article{Cole2018,
  author  = {Cole, J. M. and others},
  title   = {Experimental evidence of radiation reaction in the collision of a high-intensity laser pulse with a laser-wakefield accelerated electron beam},
  journal = {Phys. Rev. X},
  volume  = {8},
  pages   = {011020},
  year    = {2018},
  doi     = {10.1103/PhysRevX.8.011020}
}

@article{Poder2018,
  author  = {Poder, K. and others},
  title   = {Experimental signatures of the quantum nature of radiation reaction in the field of an ultraintense laser},
  journal = {Phys. Rev. X},
  volume  = {8},
  pages   = {031004},
  year    = {2018},
  doi     = {10.1103/PhysRevX.8.031004}
}

@article{Marklund2005PPCF,
  author = {Marklund, M. and Shukla, P. K. and Stenflo, L. and Brodin, G. and Servin, M.},
  title = {New low-frequency nonlinear electromagnetic wave in a magnetized plasma},
  journal = {Plasma Phys. Control. Fusion}, volume = {47}, pages = {L25}, year = {2005},
  doi = {10.1088/0741-3335/47/7/L02}}

@article{Brodin2007PRL,
  author = {Brodin, G. and Marklund, M. and Eliasson, B. and Shukla, P. K.},
  title = {Quantum-Electrodynamical Photon Splitting in Magnetized Nonlinear Pair Plasmas},
  journal = {Phys. Rev. Lett.}, volume = {98}, pages = {125001}, year = {2007},
  doi = {10.1103/PhysRevLett.98.125001}}

@article{Gomes2026,
  author  = {Gomes, T. A. O. and Bulanov, S. V. and Coelho, J. G. and Jirka, M. and Macleod, A. J. and Rueda, J. A.},
  title   = {Extending the pulsar radio population through quantum vacuum {Cherenkov} emission},
  journal = {Commun. Phys.},
  year    = {2026},
  doi     = {10.1038/s42005-026-02967-z},
  note    = {in press; arXiv:2610.02429}
}

@book{Ginzburg1970,
  author    = {Ginzburg, V. L.},
  title     = {The Propagation of Electromagnetic Waves in Plasmas},
  edition   = {2nd},
  publisher = {Pergamon},
  address   = {Oxford},
  year      = {1970}}

\end{document}